\documentclass[a4paper,10pt]{article}
\usepackage{soul}
\usepackage[usenames,dvipsnames]{color}
\usepackage{jheppub}
\usepackage{esvect}
\usepackage{comment}
\usepackage{adjustbox}
\usepackage{amsmath, amssymb, amsthm, slashed, epsf, color, graphicx, latexsym, bm, amsfonts}
\usepackage{mathrsfs}
\usepackage{tensor}
\usepackage{physics}
\usepackage{pdflscape}
\usepackage{tikz}
\usetikzlibrary{positioning, calc}
\usepackage{dsfont}
\usepackage{epsfig}
\usepackage{graphics}
\usepackage[T1]{fontenc}
\usepackage{mathtools}
\usepackage{fixme}
\fxsetup{status=draft}
\usepackage{float}
\usepackage{bbm}
\usepackage{subcaption}
\usepackage{enumerate}
\usepackage{verbatim}
\usepackage{blindtext}
\usepackage{environ}
\usepackage{quiver}
\NewEnviron{eqsp}{%
  \begin{equation}
    \begin{aligned}
      \BODY
    \end{aligned}
  \end{equation}
}
\usepackage{tikz}
  \usepackage{amsmath}
\newlength\squareheight
\makeatletter
\renewcommand*\env@matrix[1][*\c@MaxMatrixCols c]{%
  \hskip -\arraycolsep
  \let\@ifnextchar\new@ifnextchar
  \array{#1}}
\makeatother
\newtheorem{proposition}{Proposition}
\DeclareFontEncoding{LS1}{}{}
\DeclareFontSubstitution{LS1}{stix}{m}{n}
\DeclareSymbolFont{symbols2}{LS1}{stixfrak}{m}{n}
\DeclareMathSymbol{\typecolon}{\mathbin}{symbols2}{"25}
\usepackage[mathlines]{lineno}
\newcommand{\C}{\mathbb{C}}

\newcommand{\N}{\mathbb{N}}

\newcommand{\mr}[1]{\mathrm{#1}}
\newcommand{\tsf}[1]{\text{#1}}
\newcommand{\wt}[1]{\widetilde{#1}}
\newcommand{\mf}[1]{\mathfrak{#1}}

\def\im{{\mathrm{i}}}

\def\CA{{\cal A}}

\def\CD {{\cal D}}

\def\CH {{\cal H}}
\def\CI {{\cal I}}

\def\CN {{\cal N}}
\def\CO {{\cal O}}

\def\CO {{\cal O}}

\def\CH {{\cal H}}
\def\CI {{{\cal I}}}

\def\CQ {{\cal Q}}

\def\IC{\mathbb{C}}

\def\IN{\mathbb{N}}

\def\IR{{\mathbb{R}}}

\def\IZ{{\mathbb{Z}}}

\newcommand{\E}{E_q}
\newcommand{\ET}{E_{q,T}}
\newcommand{\Et}{\widetilde{E}_{q,T}}

\begin{document}
\title{Wall Crossing and Refined Kontsevich-Soibelman Operator}
\author[a]{Anindya Banerjee,}
\affiliation[a]{Department of Physics, University of Cincinnati, Cincinnati, OH 45211}
\emailAdd{ab1702@scarletmail.rutgers.edu}
\author[b]{Ranveer Kumar Singh} 
\affiliation[b]{Mani L. Bhaumik Institute for Theoretical Physics, Department of Physics and
Astronomy, University of California, Los Angeles, CA 90095, USA}
\affiliation[b]{}
\affiliation[c]{}
\emailAdd{ranveersfl@gmail.com}
\abstract{In arxiv:2511.07521, a refinement of the Kontsevich-Soibelman operator was introduced for 4d $\CN=2$ superconformal field theories which admit a source/sink chamber. The trace of the refinement was shown to correctly reproduce the Macdonald index for a large class of theories. In this paper, we propose a refinement in any chamber of a theory which admits a source/sink chamber. We show that it is invariant under crossing walls of marginal stability given that no BPS rays cross the half-plane in complex $Z_u(\gamma)$ plane corresponding to the source/sink BPS quiver as we cross the wall. This provides evidence in favor of the claim that the refined Kontsevich-Soibelman operator, if it exists, is a wall-crossing invariant. As a corollary we conjecture new formulas for Macdonald index of $(A_1,\mathfrak{g})$ Argyres-Douglas theories. We also demonstrate the invariance of the refined Kontsevich-Soibelman operator for many nonconformal Lagrangian theories.} 
\maketitle
\section{Introduction and summary}\label{sec:}
Four dimensional superconformal field theories (SCFTs) with $\mathcal{N}=2$ supersymmetry have been a valuable source of ideas on formal and geometric structures that can be used to describe quantum field theories, and have added new dimensions to the relationship between physics and mathematics. In this work, we investigate the feasibility of new wall-crossing invariants for 4d $\mathcal{N}=2$ SCFTs constructed from the Kontsevich-Soibelman monodromy operator.

We can associate with every known interacting 4d $\mathcal{N}=2$ field theory a 
continuous moduli space of vacua known as the Coulomb branch of moduli space \cite{Seiberg:1994rs}. The Coulomb branch preserves the $\mr{SU(2)}$ R-symmetry group. It was the observation of Seiberg and Witten that certain properties of the spectrum of BPS states of the theory (a subspace of the Hilbert space protected against certain classes of deformations of the theory) could be represented in terms of the geometry of a family of hyperelliptic curves fibered over this moduli space. Moreover, the spectrum of BPS states, while protected against continuous deformations, can nevertheless undergo discontinuous jumps as one crossed special loci on the base of the fibration, known as \textit{Walls of Marginal Stability} \cite{Sen:2007vb,Bilal:1996sk,Argyres:1995gd,Alexandrov:2023zjb}. These jumps came to be quantified by the Kontsevich-Soibelman wall-crossing formula (KSWCF) \cite{Kontsevich:2008fj}. Their formalism starts with the BPS charge lattice $\Gamma$ of the low energy effective theory on the Coulomb branch. This lattice is endowed naturally with the Dirac-Schwinger-Zwanziger pairing $\langle \cdot,\cdot\rangle$ and the central charge function $Z_u:\Gamma\to\mathbb{C}$ (where $u$ describes the coordinates on the base of the fibration). One then passes to the quantum torus algebra, whose elements are formal variables $X_{\gamma}$ for each $\gamma\in\Gamma$ satisfying the product rule,
\begin{equation}
    X_{\gamma}X_{\gamma'}=q^{\langle\gamma,\gamma'\rangle/2}X_{\gamma+\gamma'}~,
\end{equation}
where $q$ is an auxiliary variable which can be interpreted as the deformation quantization parameter $e^{\im\hbar}$ that comes up in going from the classical to the quantum torus \cite{Dimofte:2009bv}.

The Kontsevich-Soibelman  operator, which will play a central role in this work, is an operator acting on this quantum torus algebra. At a given point $u$ on the Coulomb branch, $\CO(q,u)$ is described in terms of a phase-ordered product of quantum dilogarithms $E_q(X_{\gamma})$ (see \eqref{eq:Eq(z)_def} for the precise definition) raised to a certain power depending on a certain index of $\gamma$ at that point on the Coulomb branch. A celebrated result of Kontsevich and Soibelman is that $\CO(q,u)$ is independent of $u$ \cite{Kontsevich:2008fj}. A byproduct of this result is that we can determine the jump in the index across a wall of marginal stability using the invariance of $\CO(q,u)$ on the two sides of the wall \cite{Gaiotto:2009hg}. 
\\\\
A central observation of \cite{Cecotti:2010fi} is that a suitably defined trace of the KS operator is related to the characters of an RCFT. Relatedly, the seminal paper \cite{Beem:2013sza,beem2014infinite} gave the construction of a 2d chiral algebra associated to any 4d $\CN=2$ SCFT such that the vacuum character of this chiral algebra is the Schur index of the 4d $\CN=2$ SCFT. Motivated by these two facts, Cordova-Shao made an interesting observation that multiplying a simple factor to the trace of the KS operator reproduces the Schur index of the 4d $\CN=2$ SCFT. In more detail 
\begin{eqsp}
    \CI_{\mr{S}}(q)=(q;q)_{\infty}^{2r}\mr{Tr}\,\CO(q;u)~,
\end{eqsp}
where $(a;q)_\infty=\prod_{n=0}^{\infty}(1-aq^n)$ is the $q$-Pochhammer symbol and $r$ is the rank of the theory, i.e., the complex dimension of the Coulomb branch of the theory. 
The $(q;q)_{\infty}^{2r}$ factor is the Schur index of $\mr{U(1)}^r$ gauge theory and is related to the fact that at generic points on the Coulomb branch, we have a $\mr{U(1)}^r$ gauge theory. The wall-crossing invariance of $\CO(q;u)$ is crucial for this conjecture to work: the theory is superconformal only at $u=0$ while the trace is generally calculated at $u\neq 0$ where we explicitly know the KS operator. This conjecture was then checked for $(A_1,\mathfrak{g})$ Argyres-Douglas theories with $\mathfrak{g}\in\{A_n,D_n,E_{6,7,8}\}$ and also for some conformal and non-conformal Lagrangian theories
\footnote{For the $\mr{SU(2)}$ with $N_f=4$ flavors, the naive trace gives divergent answer and one needs to regularize the trace in a certain way \cite{Cordova:2016uwk}.}. 
\par 
The Schur index \cite{Beem:2017ooy,Beem:2013sza} counts a subring of quarter and half-BPS operators called the Schur ring. We will not make explicit use of superconformal representations, but for an exposition, see \cite{Dolan:2002zh,Cordova:2016emh}. A more refined index, which counts the same set of operators but also keeps track of the R-charges of the operators, is the Macdonald index which we will denote by $\CI_{\mr{M}}(q,T)$ where $T$ is roughly the fugacity for the R-charge \cite{Gadde:2011uv,Gadde:2011ik}. We note here that  while the Schur index has been naturally connected to the vacuum character of a vertex operator algebra, 
\footnote{For recent generalizations of the relationship between 4d $\mathcal{N}=2$ SCFTs and VOA modules, see \cite{Deb:2025ddc,Deb:2025ypl,Chandra:2025qpv, KSn,Kim:2024dxu,Cordova:2016uwk,Cordova:2017mhb,Cordova:2017ohl}.}
the relationship between the Macdonald index and the Schur VOA is less clear. For recent developments on this subject, we refer the reader to \cite{bai2020quadratic,bruschek2011arc,Andrews:2025krn,Jiang:2026ffv,kang2026index,Kang:2025zub,Kang:2026ney,Annamalai:2026sdh}. It is natural to expect that Macdonald index of the theory can also be obtained from some refinement of the KS operator. This problem was partially solved in \cite{Andrews:2025tko} 
\footnote{See also \cite{Kim:2025klh} for similar results and relation to 3d Chern-Simons matter theories.}
for a class of theories whose Coulomb branch admits the so called ``source/sink chamber''. More precisely, \cite{Andrews:2025tko} proposed a refinement $\CO(q,T;u)$ of the KS operator $\CO(q;u)$ for $u$ in the source/sink chamber. Roughly, the prescription is to replace the quantum dilogarithm $E_{q}(X_{\gamma})$ by a refined quantum dialogarithm $E_{q,T}(X_{\gamma})$ at the source nodes and by another refinement $\wt{E}_{q,T}(X_{\gamma})$ at the sink nodes, see \eqref{eq:Eqt_def} for the definition of $E_{q,T}(X_{\gamma}),\wt{E}_{q,T}(X_{\gamma})$. Then it was conjectured that 
\begin{eqsp}
    \CI_{\mr{M}}(q;T)=(q;q)_{\infty}^{r}(qT;q)_{\infty}^{r}\mr{Tr}\,\CO(q,T;u)~,
\end{eqsp}
where now the factor $(q;q)_{\infty}^{r}(qT;q)_{\infty}^{r}$ is the Macdonald index of $\mr{U(1)}^r$ gauge theory. This conjecture was checked for $(A_1,\mathfrak{g})$ theories in \cite{Andrews:2025tko}. 
\par 
If we follow the logic of Cordova-Shao conjecture, then we may expect that the refined KS operator $\CO(q,T;u)$, if it exists at any point on the Coulomb branch, is a wall-crossing invariant. The main goal of this paper is to give a refinement of the KS operator in another chamber of the Coulomb branch. The refinement we propose is only for theories which admit a source/sink chamber. For the unrefined KS operator, the invariance is understood using the \textit{pentagon identity} for the quantum dilogarithm: for $\gamma_1,\gamma_2$ satisfying $\langle\gamma_1,\gamma_2\rangle=1$, the pentagon identity \cite{Faddeev:1993rs,goncharov2008pentagon} is 
\begin{eqsp}
E_{q}(X_{\gamma_1}) E_{q}(X_{\gamma_2})=E_{q}(X_{\gamma_2}) E_{q}(X_{\gamma_1+\gamma_2}) E_{q}(X_{\gamma_1})~.     
\end{eqsp}
Our main observation is that the refined quantum dilogarithms $E_{q,T}(X_{\gamma})$ and $\wt E_{q,T}(X_\gamma)$ satisfy a pentagon identity, albeit more complicated. The generalization of the pentagon identity leads to certain operations on the quantum torus algebra, namely the twist operator $\sigma_{\mu,T}$ and the dressing operator $\CD_T$, see \eqref{eq:twist_op_def} and \eqref{eq:CD_T_def} for the definition. These operations are defined using the source/sink nodes and hence the refinement that we propose assumes that the theory admits a source/sink chamber. By CPT symmetry, the KS operator can always be written as 
\begin{eqsp}
    \CO(q;u)=\CO_-(q;u)\CO_+(q;u)~,
\end{eqsp}
where $\CO_+(q;u)$ is the product over quantum dilogarithms from particles and $\CO_-(q;u)$ is the product over quantum dilogarithms from antiparticles. The refined KS operator is then defined by 
\begin{eqsp}
\CO(q,T;u)=\CD_T(\sigma_{\mu,T}^{-1}(\CO)_-(q;u)))\sigma_{\mu,T}(\CO_+(q;u))~.     
\end{eqsp}
We then prove that (see Theorem \ref{conj:wall_cross_inv}) the refined operator is constant along a path on the Coulomb branch such that no BPS antiparticle becomes a particle and vice-versa along the path. 
\par 
\paragraph{}
To demonstrate the theorem, we determine the refined KS operator in two chambers of the Coulomb branch which requires us to know the BPS spectrum in two different chambers. 
The BPS spectrum of a 4d $\mathcal{N}=2$ SCFT may satisfy the \emph{quiver property} \cite{Cecotti:2012se}, in which case this spectrum may be represented in terms of a BPS quiver \cite{Denef:2002ru}. Roughly, the quiver property holds when the lattice of BPS charges $\Gamma$ admits a basis $\{\gamma_i\}$ in which basis, every occupied BPS state may be represented as a finite positive linear combination
\begin{equation}
    \gamma=\sum_{i}n_i\gamma_i, \quad n_i\geq 0~.
\end{equation}
The technology of BPS quivers allows us to carve out special subclasses of 4d $\mathcal{N}=2$ SCFTs, the so-called \emph{complete} 4d $\CN=2$ theories \cite{Cecotti:2011rv}. 
Formally, complete theories satisfy the property that the number of independent central charges in the theory equals the rank of the BPS charge lattice $\Gamma$. Equivalently, the number of parameters (Coulomb moduli, couplings, masses) is equal to $2r+f$, where $f$ is the rank of the flavor symmetry group and $r$ is the complex dimension of the Coulomb branch. Complete theories in this sense have been classified \cite{Cecotti:2011rv}, and they include all Class S theories \cite{Gaiotto:2009hg,Gaiotto:2009we} obtained from exactly two M5 branes wrapping a punctured Riemann surface $C_{g,n}$, as well as certain other families. Theories which admit a source/sink chamber form a subclass of complete theories. Examples of such theories include the $(A_1,\mathfrak{g})$ Argyres-Douglas theories, $\mr{SU(2)}$ gauge theories with $N_f=0,2,3$ flavors. 
A useful property of complete theories is that one can get the BPS spectrum of the theory in a given chamber by solving a \textit{quiver quantum mechanics} problem \cite{Alim:2011ae,Alim:2011kw}. Alternatively, one can also use the \textit{mutation method} to determine the BPS spectrum in a given chamber. We give a concise summary of the mutation method in \autoref{sec:mut_method}. 
\par 
Using the mutation method, we determine the BPS spectrum of a list of theories in a chamber different from the source/sink chamber.   
We then demonstrate the theorem by checking that the trace of the refined KS operator in the two chambers is the same. As a corollary, we obtain new formulas for the Macdonald index of $(A_1,\mathfrak{g})$ theories. We also demonstrate the theorem for some nonconformal Lagrangian theories which admit a source/sink chamber. Even though the trace of the refined KS operator does not give any useful index in these cases, the traces in two different chambers match. In particular, for pure SU(2) super Yang-Mills theory, we check that the trace of the refined KS operator in the weak coupling (with infinitely many BPS states) and in the strong coupling chamber (with 2 BPS states) matches. 
\par 
It is important that no BPS antiparticle becomes a particle or vice-versa on the path for the refined KS operator to be invariant on the path. We show in \autoref{sec:non_ex} that the trace of the refined KS operator in two different chambers does not agree if to go from one chamber to the other a BPS antiparticle becomes a particle or vice-versa. 
\\\\
The article is organized as follows: in \autoref{sec:mut_method} we discuss the BPS quiver, quiver mutation and the  mutation method for determining the BPS spectrum of a complete 4d $\CN=2$ theory in a given chamber. This is a general discussion from \cite{Cecotti:2010fi,Alim:2011ae,Alim:2011kw}. We then apply the method to determine the BPS spectrum of $(A_1,\mathfrak{g})$ theories in a chamber which we call the Coxeter chamber. In \autoref{sec:KS_refine}, we introduce the twist and dressing operators and describe the refinement of the KS operator for theories which admit a source/sink chamber. We then prove the main theorem and provide motivation for the refinement. In \autoref{sec:thm_demons}, we demonstrate Theorem \ref{conj:wall_cross_inv} by computing the trace of the refined KS operator in the Coxeter chamber of $(A_1,\mathfrak{g})$ theories and matching it to the trace in the source/sink chamber. We also demonstrate the theorem for some Lagrangian theories. Finally, in \autoref{sec:non_ex}, we discuss some cases when the hypothesis of Theorem \ref{conj:wall_cross_inv} is not satisfied. This discussion serves to illustrate the extent to which the refined KS operator is a wall-crossing invariant.


%
%
\section{BPS spectrum from quiver mutations}\label{sec:mut_method}
In this section, we determine the BPS spectrum of $(A_1,\mf g)$ theories in a chamber different from the source/sink chamber. This will be important when we demonstrate our proposal for the refinement of the KS operator in a non source/sink chamber. We start by introducing and reviewing necessary preliminaries. 
\subsection{BPS spectrum from BPS quiver}
We summarize various various facts about BPS quivers following \cite{Alim:2011ae,Alim:2011kw}, the readers can consult \cite{Alim:2011ae,Alim:2011kw} for claimed results.
\par 
At generic points on the Coulomb branch, the low energy effective theory is that of an abelian $\mr{U(1)}^r$ gauge theory, where $r$ is the rank of the theory. We also have the following data:
\begin{enumerate}
    \item A $(2r+f)$-dimensional charge lattice $\Gamma$, where $f$ is the rank of the flavor group of the theory. The (finite or infinite number of) BPS particles at any point $u$ on the Coulomb branch are elements of $\Gamma$. We denote this subset of $\Gamma$ by $\Gamma_u\subseteq\Gamma$.
    \item An antisymmetric pairing $\langle\cdot,\cdot\rangle:\Gamma\times\Gamma\to \C$.
    \item The central charge function $Z_u:\Gamma\to\C$. When the Coulomb branch point $u$ is understood we write $Z_\gamma:=Z_u(\gamma)$ for $\gamma\in\Gamma$.
\end{enumerate}
By CPT symmetry, given a BPS particle of charge $\gamma\in\Gamma$, there exists another BPS particle of charge $-\gamma$, which we will call \textit{antiparticle} to the BPS \textit{particle} of charge $\gamma$. Let us now discuss BPS quivers associated to points on the Coulomb branch.
\subsubsection{BPS Quiver and quiver mutation}
At a fixed point $u$ on the Coulomb branch, the BPS particles and antiparticles depend on the choice of a half-plane in the complex $Z_u(\gamma)$-plane. Given any half-plane $\CH$ in complex $Z_u(\gamma)$-plane, the BPS particles with charges $\gamma\in\Gamma_u$ such that $Z_u(\gamma)\in\CH$ are called BPS particles and all other \textit{BPS particles} with charges $\gamma\in\Gamma_u$ such that $Z_u(\gamma)\in\IC\backslash
\CH$ are called \textit{BPS antiparticles}.  
Assume that there exists a set of $2r+f$ charges $\{\gamma_i\}\subset\Gamma$, called \textit{elementary BPS hypermultiplets}, such that
\footnote{$\IN$ includes 0, i.e., it is the set of nonnegative integers.}
\begin{eqsp}\label{eq:ele_BPS_exist}
    \{\gamma\in\Gamma_u:Z_u(\gamma)\in\CH\}\subseteq C_+:=\left\{\sum_{i=1}^{2r+f}n_i\gamma_i:n_i\in\IN\right\}~.
\end{eqsp}
$C_+$ is called the \textit{positive cone} and elements of $C_+$ are called \textit{positive charges}. 
One can show that elementary BPS hypermultiplets, if they exist, are unique up to permutation. Moreover, there exist BPS particles with elementary BPS hypermultiplet charges.
\\\\
A \textit{BPS quiver}
\footnote{We stress that there are theories which do not satisfy this assumption in \autoref{eq:ele_BPS_exist}, i.e., there does not exist elementary BPS hypermutliplets for any choice of half-plane $\CH$. A notable example is $\CN=4$ super Yang-Mills theory with gauge group SU(2). We will restrict to 4d $\CN=2$ theories which admit elementary BPS hypermutliplets in some chambers of the moduli space.}
$Q_{\CH}$ associated to the half-plane $\CH$ of the theory is the graph obtained obtained by the following rules:
\begin{enumerate}
    \item Draw $2r+f$ nodes, one for each elementary BPS hypermultiplet.
    \item For each pair $i,j$, draw $|\langle\gamma_i,\gamma_j\rangle|$ arrows from $i$ to $j$ if $\langle\gamma_i,\gamma_j\rangle>0$ and from $j$ to $i$ if $\langle\gamma_i,\gamma_j\rangle<0$.
\end{enumerate}
At the moment, BPS quivers can be associated to a theory only if we know the BPS spectrum of the theory. We will see momentarily that the BPS spectrum can be read off from a BPS quiver if we know its existence from other techniques.
\par 
It will be useful to characterize the half-plane $\CH$ by $\vartheta_{\CH}\in\IR$ such that the half-plane in polar coordinates is described by $\IR_{\geq 0}\times [\vartheta_{\CH},\vartheta_{\CH}+\pi)$. We may imagine moving on the Coulomb branch such that a BPS particle exits $\CH$ and the corresponding BPS antiparticles enters $\CH$. These are precisely the points $u$ such that 
\begin{eqsp}
    \mr{Arg}\,Z_u(\gamma)=\vartheta_{\CH}~,
\end{eqsp}
for some $\gamma\in\Gamma_u$. Following
\cite{Kontsevich:2008fj,Alim:2011ae}, we will call such real codimension 1 loci \textit{walls of second kind}. These walls are distinct from the \textit{walls of marginal stability} which are real codimension 1 loci on the Coulomb branch where central charge of two BPS particles become parallel. Crossing a wall of the second kind does not change the BPS spectrum of the theory but gives a dual description of the BPS spectrum. The dual description of the BPS spectrum on the other side of a wall of the second kind is captured by a BPS quiver obtained from the BPS quiver $Q_{\CH}$ by an operation called \textit{quiver mutation}. Suppose that as we move $u$ across a  wall of the second kind, some nodes of $Q_{\CH}$ exits the half-plane $\CH$.    
Quiver mutation is a transformation of the elementary BPS hypermultiplets such that the transformed elementary BPS hypermultiplets $\{\wt{\gamma}_i\}$ satisfy \autoref{eq:ele_BPS_exist} for $u$ on the other side of the wall. Suppose the node $\gamma_k$ of $Q_{\CH}$ exits as we cross the wall. Then the transformed elementary BPS hypermultiplets are given by \cite{Alim:2011ae,Alim:2011kw}
\begin{eqsp}
    \mu_k(\gamma_k)&=-\gamma_k~,
    \\
    \mu_k(\gamma_j)&=\begin{cases}
        \gamma_j+\langle\gamma_j,\gamma_k\rangle\gamma_k,&\langle\gamma_j,\gamma_k\rangle>0,
        \\
        \gamma_j,&\langle\gamma_j,\gamma_k\rangle\leq 0,
    \end{cases},\quad j\neq k~.
\end{eqsp}
If multiple nodes of $Q_{\CH}$ exit, then we simply apply $\mu_k$ for all the corresponding elementary BPS hypermultiplet in the \textit{order} in which the elementary BPS hypermultiplets exit $\CH$. The BPS quiver at $u$ across the wall is obtained by applying  the following rules of quiver mutation on $Q_{\CH}$ at each exited node in the order of in which the node exits $\CH$: quiver mutation at the $k$-th node are the following steps
\begin{enumerate}
    \item In the mutated quiver, denoted by $\mu_k(Q_{\CH})$, reverse all arrows at the node $k$.
    \item Replace the number and direction of arrows between each $i\neq j\neq k$ as shown in \autoref{fig:quiver_mutation}. Note that if the arrows between $i,k$ and $j,k$ do not form a path, for example in the case $i\overset{r}{\longrightarrow}k\overset{s}{\longleftarrow}$, then we de not draw new arrows between $i,j$.  
    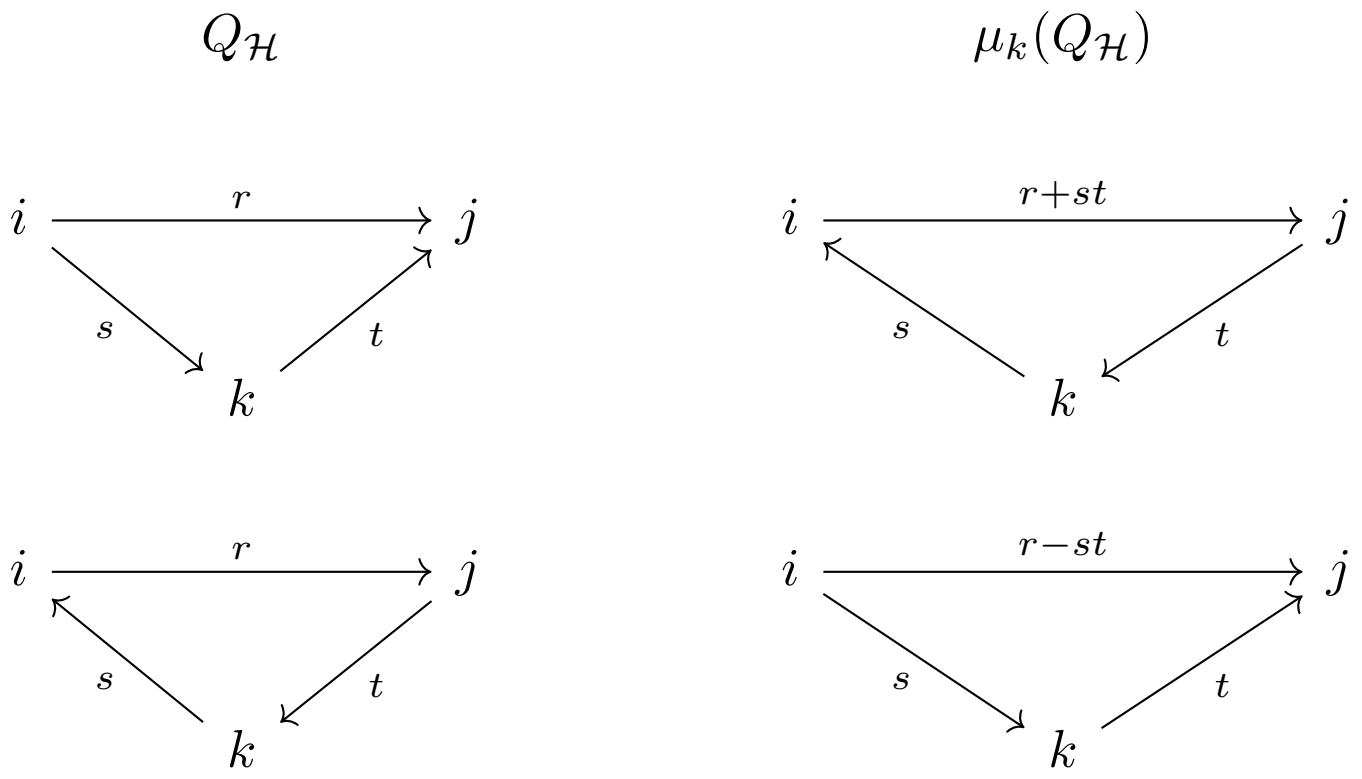
\begin{figure}
        \centering
        \[\begin{tikzcd}
	& Q_{\CH} &&&& {\mu_k(Q_{\CH})} & \\
	i && j && i && j \\
	& k &&&& k \\
	i && j && i && j \\
	& k &&&& k
	\arrow["r", from=2-1, to=2-3]
	\arrow["s"', from=2-1, to=3-2]
	\arrow["{r+st}", from=2-5, to=2-7]
	\arrow["t", from=2-7, to=3-6]
	\arrow["t"', from=3-2, to=2-3]
	\arrow["s", from=3-6, to=2-5]
	\arrow["r", from=4-1, to=4-3]
	\arrow["s"', tail reversed, no head, from=4-1, to=5-2]
	\arrow["t", from=4-3, to=5-2]
	\arrow["{r-st}", from=4-5, to=4-7]
	\arrow["s"', from=4-5, to=5-6]
	\arrow["t"', from=5-6, to=4-7]
\end{tikzcd}\]
        \caption{Quiver mutation at node $k$. The notation $i\overset{r}{\longrightarrow}j$ means that there are $|r|$ arrows from $i\to j$ for $r\geq 0$ and from $j\to i$ for $r<0$. Figure adapted from \cite{Cecotti:2010fi}.}
        \label{fig:quiver_mutation}
    \end{figure}
\end{enumerate}
Two BPS quivers are said to be \textit{mutation equivalent} if they are related by a quiver mutation. We will call an equivalence class under quiver mutations as a \textit{mutation class}. As already noted, each element of a mutation class gives an equivalent way of describing the BPS spectrum of the theory in a fixed chamber in the Coulomb branch. We emphasize that two BPS quivers in the same mutation class describe the same BPS spectrum in different duality frames of the theory but in the same chamber of the moduli space. On the other hand, various choice of orderings of mutation nodes in the mutation method applied to a \textit{fixed} BPS quiver determine the BPS spectrum of theory in different chambers of the moduli space in the same duality frame. 
\subsubsection{The mutation method}
Now suppose, we want to determine the BPS spectrum at a point $u$ on the Coulomb branch. Fix a half-plane $\CH$ and its associated elementary BPS hypermultiplets $\{\gamma_i\}_{i=1}^{2r+f}$ satisfying \autoref{eq:ele_BPS_exist}. An element of $C_+$ is occupied by a BPS particle if it is $\Pi$-\textit{stable} in the sense of \cite{Douglas:2000ah}. As explained in \cite{Alim:2011ae,Alim:2011kw} one can determine which elements of $C_+$ are $\Pi$-stable by studying the quiver quantum mechanics or quiver representation theory. The mutation method is a shortcut to solving the linear algebraic equations for $\Pi$-stability. The mutation method produces a list of charges of all BPS particles \cite{Alim:2011ae,Alim:2011kw} in some finite-chamber (i.e., in a chamber with finitely many BPS particles).  
%
The idea is to slowly rotate $\CH\to e^{\im\theta}\CH$ by a $\pi$-rotation to $e^{\im\pi}\CH$ and keep mutating successively at the nodes of the quiver which exit the half-plane. At the end of the $\pi$-rotation, we end up with the original quiver with the nodes replaced by $\{-\gamma_i\}$ up to some permutation. The list of all mutated nodes of the quiver gives the charges of the BPS particles. The negative of the charges of the BPS particles then gives the charges of the BPS antiparticles and hence we have the full spectrum. Clearly, the order in which the nodes of the quiver are mutated in this process depends on the ordering of Arg$\,Z_{u}(\gamma_i)$, which in turn depends on the chamber. If we are only interested in determining the BPS spectrum in some chamber, we can mutate at the \textit{positive nodes}, i.e., nodes whose charges are positive charges (elements of $C_+$), of the quiver in \textit{any} ordering 
we choose.
\footnote{One can imagine that an arbitrary choice of phase ordering might be inconsistent. For example, for any pair of charges $\gamma,\gamma'$, if $\mr{Arg}\,Z_{\gamma}>\mr{Arg}\,Z_{\gamma'}$ then we must have $\text{Arg}\,Z_{\gamma}>\text{Arg}\,Z_{\gamma+\gamma'}>\text{Arg}\,Z_{\gamma'}$. It then means that we should not be allowed to mutate at the nodes $\gamma,\gamma',\gamma+\gamma'$ in that order. Indeed, one can show that such a situation never arises \cite{Alim:2011kw}. In particular, once we mutate at $\gamma$, we cannot have both $\gamma+\gamma'$ and $\gamma'$ as nodes in the mutated quiver.}
It then remains to check that there exists a chamber in the Coulomb branch which realizes that phase ordering. It turns out that there are theories for which any chosen phase ordering is realized by a chamber in the Coulomb branch. Such theories are called \textit{complete} 4d $\CN=2$ theories and have been extensively studied and classified in \cite{Cecotti:2011rv}. We refer the reader to \cite[Section 3.2]{Alim:2011kw} for an illustration of the procedure above. 
\par
Given a BPS quiver, various orderings of mutation at the positive nodes gives the BPS spectrum in various distinct 
\footnote{Note that two distinct orderings of mutation at positive nodes necessarily gives BPS spectrum in two distinct chambers since for ordering of phases of central charge to change, atleast two charges must align at some point and hence a wall of marginal stability must be crossed to change the phase ordering.}
chambers of the Coulomb branch. But typically, this does not cover the entire moduli space. If the theory has only finite chambers, then one can hope to cover the entire moduli space by applying the mutation method to various BPS quivers in the same mutation class. We refer the reader to \cite[Section 3.1.1]{Alim:2011ae} for an example illustrating the walls of marginal stability and walls of the second kind and how quiver mutation relates the two. 
\subsection{A non source/sink chamber of $(A_1,\mf g)$ theories}\label{sec:Coxeter_cham}
Recall that a source/sink chamber in the Coulomb branch admits a source/sink BPS quiver in the mutation class associated to the chamber. 
In this section, we determine the BPS spectrum of $(A_1,\mf g)$ theories in a non source/sink chamber using the mutation method discussed above. We will use it to test our proposal for the refined KS operator in \autoref{sec:KS_refine} below. Recall that in the source/sink chamber, the sink nodes have larger phases compared to source nodes. Moreover, since any two sink (source) nodes are not connected by an arrow, mutating at a  sink (source) node does not affect other sink (source) nodes. Thus, the ordering of phases of sink (source) nodes does not affect the mutation method. We will do this in the following  recursive steps:
\begin{itemize}
    \item Step 1: Mutate at all sinks. The order does not matter. 
    \item Step $t+1$: Mutate at the sinks in the quiver obtained at Step $t$. 
    \item Continue the process until the original quiver is obtained with nodes $-\gamma_i$.
\end{itemize}
Below we will prove that the process terminates. 
We will call the mutation given by the composition of the mutations in each step above as \textit{Coxeter mutation} and the chamber corresponding to the quiver obtained at the end of Coxeter mutation as the \textit{Coxeter chamber}, the terminology will be justified in Proposition \ref{prop:cox_chamber} below. The fact that the Coxeter chamber exists is a nontrivial consequence of the fact that $(A_1,\mf g)$ theories are complete 4d $\CN=2$ theories. 
Let us denote the nodes which get mutated at step $t$ by $M(t)$. Then the total number of BPS particles in the Coxeter chamber is
\begin{eqsp}
    \sum_{t}|M(t)|~.
\end{eqsp}
The following proposition justifies the terminology.
\begin{prop}\label{prop:cox_chamber}
The following is true for the Coxeter mutation and Coxeter chamber of the $(A_1,\mf g)$ theory.
\begin{enumerate}
    \item The Coxeter mutation is a composition of $h(\mf g)$ mutations given by the steps in the procedure above, where $h(\mf g)$ is the Coxeter number of $\mf g$. This justifies the terminology.
    \item The number of BPS particles in the Coxeter chamber is $|\Delta^+_{\mf g}|$, where $\Delta^+_{\mf g}$ denotes the positive roots of $\mf g$. In equations
    \begin{eqsp}
        \sum_{t=1}^{h(\mf g)}|M(t)|=|\Delta^+_{\mf g}|~.
    \end{eqsp}
    \item The BPS particles in $M(t)$ for each $t$ are local, i.e., $\langle\gamma,\gamma'\rangle=0$ for $\gamma,\gamma'\in M(t)$.
    \item We have 
    \begin{eqsp}\label{eq:phase_ord_prop}
        \mr{Arg}\,Z_{\tilde{\gamma}_1}>\mr{Arg}\,Z_{\tilde{\gamma}_2}>\dots>\mr{Arg}\,Z_{\tilde{\gamma}_t}>\mr{Arg}\,Z_{\tilde{\gamma}_{t+1}}>\dots>\mr{Arg}\,Z_{\tilde{\gamma}_{h^\vee(\mf g)}}~,
    \end{eqsp}
    for any choice of $\{\tilde{\gamma}_t\in M(t)\}_{t=1}^{h(\mf g)}$.
\end{enumerate}
\end{prop}
\begin{proof}
Let us start by determining what happens at Step 1. Since the quiver in the source/sink chamber is simply the Dynkin diagram of $\mf g$, we can label the nodes $\gamma_i$ by the simple roots of $\mf g$.  Let $A_{ij}(\mf g)$ be the Cartan matrix of $\mf g=\mf a,\mf d,\mf e$. Clearly, $A_{ii}=2$ and $A_{ij}=-1$ if $i\sim j$, i.e., $i$ and $j$ are connected by an arrow in the Dynkin diagram of $\mf g$. Let $s_i$ be the Weyl reflection corresponding to simple roots of $\mf g$. Then by using the labeling of nodes of the BPS quiver in terms of simple roots, we have the action of $s_i$ on the nodes $\gamma_i$. More explicitly:
\begin{eqsp}\label{eq:s_i_act_gammaj}
 s_i(\gamma_j)=\gamma_j-A_{ji}\gamma_i=\begin{cases}
     -\gamma_j&i=j,
     \\
     \gamma_j+\gamma_i&i\sim j,
     \\
     \gamma_j&\text{otherwise}.
 \end{cases}
\end{eqsp}
Let $\Pi_-$ be the set of source nodes and $\Pi_+$ be the set of sink nodes in the quiver so that the set of all nodes is $\Pi:=\Pi_+\sqcup\Pi_-$. Then define the operator 
\begin{eqsp}
 s_\pm:=\prod_{i\in\Pi_{\pm}}s_i~,   
\end{eqsp}
where the product simply means composition of maps. Then from \autoref{eq:s_i_act_gammaj} we get 
\begin{eqsp}\label{eq:s_pm_act_gammai}
    s_{\pm}(\gamma_i)=\begin{cases}
     -\gamma_i&i\in\Pi_{\pm},
     \\
     \gamma_i+\sum_{j\sim i}\gamma_j&i\in\Pi_{\mp}.
 \end{cases}
\end{eqsp}
Then since for any source node $\gamma_j$, $\langle\gamma_j,\gamma_i\rangle=1$ for both the neighboring (sink) nodes $\gamma_i$, we see that after Step 1, the mutated BPS quiver has nodes $s_+(\Pi)$. Next, since the two neighboring (source) nodes, say $\gamma_j,\gamma_k$, of any sink node, say $\gamma_i$, are not connected by a path (the arrows are of the form $\gamma_j\longrightarrow \gamma_i
\longleftarrow\gamma_k$), we do not have extra  arrows between nodes $s_+(\gamma_j)$ and $s_+(\gamma_k)$. Thus the mutated quiver after Step 1 has nodes $s_+(\Pi)$ and for every arrow between $\gamma_j$ and $\gamma_k$ there is a reversed arrow between $s_+(\gamma_j)$ and $s_+(\gamma_k)$. Now the nodes $s_+(\gamma_i),i\in\Pi_-$ have become sinks. So in Step 2, we mutate them. Mutation rules imply that for $i\in\Pi_-$ we have 
\begin{eqsp}
    s_+(\gamma_i)\to -s_+(\gamma_i)=s_+s_-(\gamma_i)~,
\end{eqsp}
and for $i\in \Pi_+$ we have 
\begin{eqsp}
    s_+(\gamma_i)\to s_+(\gamma_i)+\sum_{j\sim i}s_+(\gamma_j)&=-\gamma_i+\sum_{j\sim i}\left(\gamma_j+\sum_{k\sim j}\gamma_k\right)
    \\
    &=s_+s_-(\gamma_i)~,
\end{eqsp}
where the last step follows by \autoref{eq:s_pm_act_gammai}. Write 
\begin{eqsp}
   c:=s_+s_-=\prod_{i\in\Pi}s_i~, 
\end{eqsp}
for the \textit{Coxeter element} of the Weyl group of $\mf g$.
We conclude that at Step 2, the nodes of the quiver is $c(\Pi)$ and for each arrow between $\gamma_i,\gamma_j$ there is an arrow (with same directionality) between $c(\gamma_i)$ and $c(\gamma_j)$. Following the same analysis, we find that the after $t$ steps, the nodes of the quiver are, for $t$ even $c^{t/2}(\Pi)$, and for $t$ odd $c^{(t-1)/2}s_+(\Pi)$. The order of any Coxeter element is the Coxeter number $h(\mf g)$ and hence after $2h(\mf g)$ steps we get the original quiver, i.e, we have rotated the plane $\CH$ a full circle. 
Thus halfway along the process, every particle must have exited and become antiparticle, i.e., we must have rotated the half plane $\CH$ by $\pi$. It follows that the process ends at Step $h(\mf g)$. Counting the number of BPS states is done as follows: if the Coxeter number is even, then the number of mutated nodes at Step $h(\mf g)$ is simply $\frac{h(\mf g)}{2}|\Pi|$ since in two steps all nodes are mutated. Using $|\Delta^+_{\mf g}|=\frac{h(\mf g)}{2}|\Pi|$ (see for example \cite[Section 3.18]{humphreys1990reflection}), the statement (2) follows. For $\mf g=\mf{a,d,e}$, the Coxeter number is odd only for $\mf a_{2n}$ \cite[Section 3.18]{humphreys1990reflection} for which there are equal number of sources and sinks. Thus the number of mutated nodes at the end of $\frac{h(\mf g)-1}{2}|\Pi|+\frac{|\Pi|}{2}=\frac{h(\mf g)}{2}|\Pi|$.  
To determine the charges of the BPS particles, we need to determine the sets $M(t)$. Following the above analysis, we find that 
\begin{eqsp}
    M(2s+1)=c^s(\Pi_+)~,\quad M(2s+2)=c^ss_+(\Pi_-)~,\quad s=0,1,\dots
\end{eqsp}
The successive action of a Coxeter element on any nonempty subset of positive roots generates the entire set of positive roots \cite[Section 3.18, Proof of Proposition]{humphreys1990reflection}. Since the nodes $\Pi_{\pm}$ correspond to simple (and hence positive) roots and $s_+(\Pi_-)$ is a subset of positive roots, we conclude that the charges of BPS particles is in 1--1 correspondence with the set of positive roots of $\mf g$, the correspondence given by 
\begin{eqsp}\label{eq:pos_root_charge}
    \sum_{i=1}^{|\Pi|}n_i\gamma_{i}\longleftrightarrow \sum_{i=1}^{|\Pi|}n_i\alpha_i\in\Delta^+_{\mf g}~,
\end{eqsp}
where $\{\alpha_i\}_{i=1}^{|\Pi|}$ are the simple roots of $\mf g$.
Next, using \autoref{eq:s_pm_act_gammai}, one can prove that 
\begin{eqsp}
    \langle s_{\pm}(\gamma_i),s_{\pm}(\gamma_j)\rangle=\langle\gamma_i,\gamma_j\rangle~.
\end{eqsp}
Then since each pair of nodes in $\Pi_+$ or $\Pi_-$ is local, we conclude that each pair of nodes in $M(t)$ are local for all $t$. The phase ordering in \autoref{eq:phase_ord_prop} follows from the general rules of mutation method. This completes the proof. 
\end{proof}
Let us look at some examples. 
\subsubsection{$(A_1,A_{n})$ theory}
We choose the source/sink chamber in which the even nodes are sinks, and the odd nodes are sources. The Coxeter number of $A_{n}$ is $n+1$. Thus, we need to perform $n+1$ mutations to determine the BPS spectrum in the Coxeter chamber. We demonstrate this explicitly for $n=4$ in  \autoref{fig:A_4_mutation} below. 
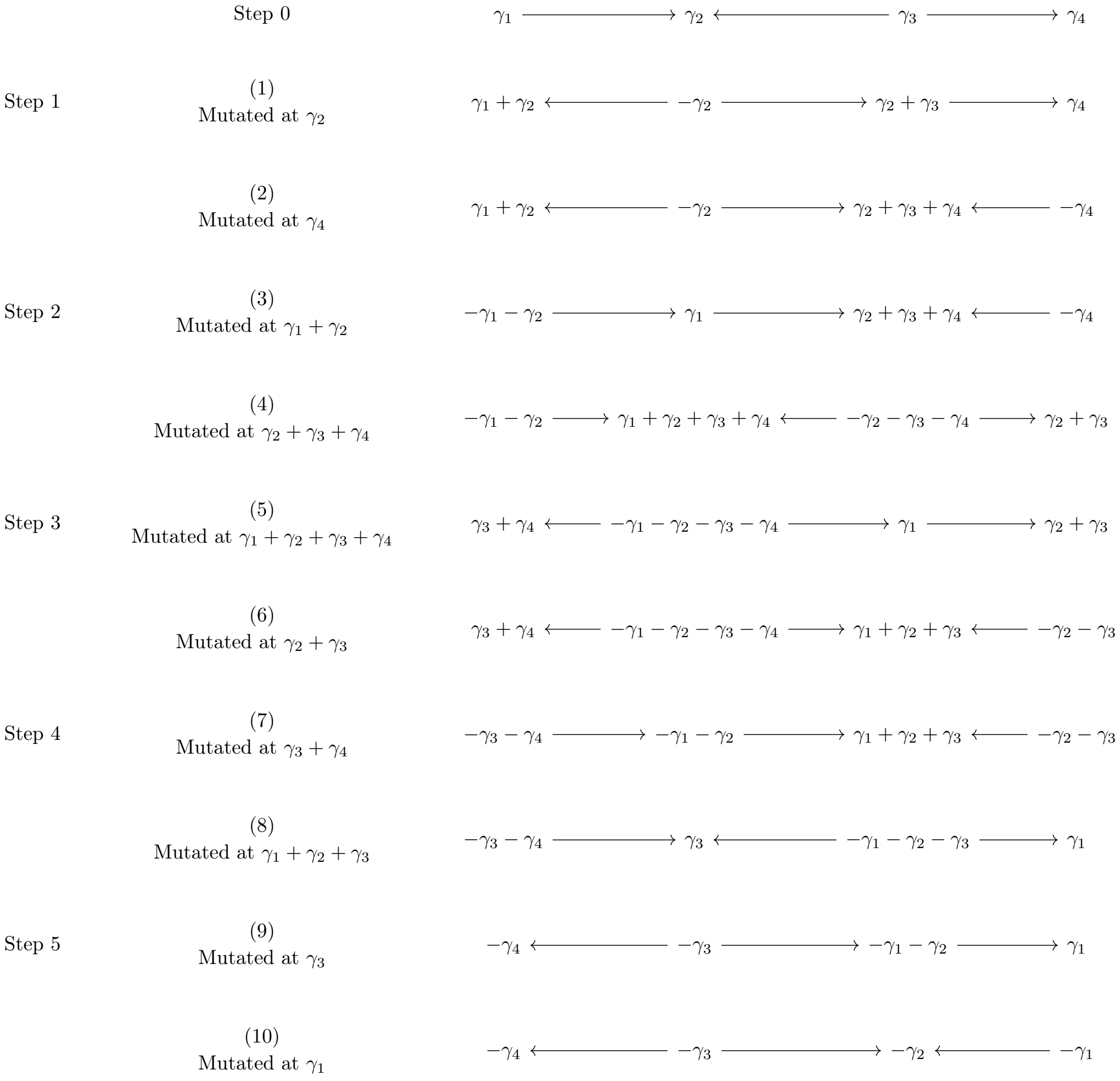
\begin{figure}[H]
    \centering
    \begin{adjustbox}{width=0.9\textwidth}
\begin{tikzcd}
	& {\text{Step 0}} & {\gamma_1} & {\gamma_2} & {\gamma_3} & {\gamma_4} \\
	{\text{Step 1}} & \begin{array}{c} (1)\\\text{Mutated at }\gamma_2 \end{array} & {\gamma_1+\gamma_2} & {-\gamma_2} & {\gamma_2+\gamma_3} & {\gamma_4} \\
	& \begin{array}{c} (2)\\\text{Mutated at }\gamma_4 \end{array} & {\gamma_1+\gamma_2} & {-\gamma_2} & {\gamma_2+\gamma_3+\gamma_4} & {-\gamma_4} \\
	{\text{Step 2}} & \begin{array}{c} (3)\\\text{Mutated at }\gamma_1+\gamma_2 \end{array} & {-\gamma_1-\gamma_2} & {\gamma_1} & {\gamma_2+\gamma_3+\gamma_4} & {-\gamma_4} \\
	& \begin{array}{c} (4)\\\text{Mutated at }\gamma_2+\gamma_3+\gamma_4 \end{array} & {-\gamma_1-\gamma_2} & {\gamma_1+\gamma_2+\gamma_3+\gamma_4} & {-\gamma_2-\gamma_3-\gamma_4} & {\gamma_2+\gamma_3} \\
	{\text{Step 3}} & \begin{array}{c} (5)\\\text{Mutated at }\gamma_1+\gamma_2+\gamma_3+\gamma_4 \end{array} & {\gamma_3+\gamma_4} & {-\gamma_1-\gamma_2-\gamma_3-\gamma_4} & {\gamma_1} & {\gamma_2+\gamma_3} \\
	& \begin{array}{c} (6)\\\text{Mutated at }\gamma_2+\gamma_3 \end{array} & {\gamma_3+\gamma_4} & {-\gamma_1-\gamma_2-\gamma_3-\gamma_4} & {\gamma_1+\gamma_2+\gamma_3} & {-\gamma_2-\gamma_3} \\
	{\text{Step 4}} & \begin{array}{c} (7)\\\text{Mutated at }\gamma_3+\gamma_4 \end{array} & {-\gamma_3-\gamma_4} & {-\gamma_1-\gamma_2} & {\gamma_1+\gamma_2+\gamma_3} & {-\gamma_2-\gamma_3} \\
	& \begin{array}{c} (8)\\\text{Mutated at }\gamma_1+\gamma_2+\gamma_3 \end{array} & {-\gamma_3-\gamma_4} & {\gamma_3} & {-\gamma_1-\gamma_2-\gamma_3} & {\gamma_1} \\
	{\text{Step 5}} & \begin{array}{c} (9)\\\text{Mutated at }\gamma_3 \end{array} & {-\gamma_4} & {-\gamma_3} & {-\gamma_1-\gamma_2} & {\gamma_1} \\
	& \begin{array}{c} (10)\\\text{Mutated at }\gamma_1 \end{array} & {-\gamma_4} & {-\gamma_3} & {-\gamma_2} & {-\gamma_1}
	\arrow[from=1-3, to=1-4]
	\arrow[from=1-5, to=1-4]
	\arrow[from=1-5, to=1-6]
	\arrow[from=2-4, to=2-3]
	\arrow[from=2-4, to=2-5]
	\arrow[from=2-5, to=2-6]
	\arrow[from=3-4, to=3-3]
	\arrow[from=3-4, to=3-5]
	\arrow[from=3-6, to=3-5]
	\arrow[from=4-3, to=4-4]
	\arrow[from=4-4, to=4-5]
	\arrow[from=4-6, to=4-5]
	\arrow[from=5-3, to=5-4]
	\arrow[from=5-5, to=5-4]
	\arrow[from=5-5, to=5-6]
	\arrow[from=6-4, to=6-3]
	\arrow[from=6-4, to=6-5]
	\arrow[from=6-5, to=6-6]
	\arrow[from=7-4, to=7-3]
	\arrow[from=7-4, to=7-5]
	\arrow[from=7-6, to=7-5]
	\arrow[from=8-3, to=8-4]
	\arrow[from=8-4, to=8-5]
	\arrow[from=8-6, to=8-5]
	\arrow[from=9-3, to=9-4]
	\arrow[from=9-5, to=9-4]
	\arrow[from=9-5, to=9-6]
	\arrow[from=10-4, to=10-3]
	\arrow[from=10-4, to=10-5]
	\arrow[from=10-5, to=10-6]
	\arrow[from=11-4, to=11-3]
	\arrow[from=11-4, to=11-5]
	\arrow[from=11-6, to=11-5]
\end{tikzcd}
\end{adjustbox}
    \caption{Coxeter mutation of a source/sink quiver of the $(A_1,A_4)$ theory.}
    \label{fig:A_4_mutation}
\end{figure}
Let us introduce the notation 
\begin{eqsp}
    \gamma_{[a,b]}:=\gamma_a+\gamma_{a+1}+\dots+\gamma_b~,\quad a\leq b~.
\end{eqsp}
Using this notation, we list the BPS particles in the Coxeter chamber for $n=2,3,4,5,6$ in the increasing order of the phase of the central charge: 
\begin{eqsp}
(A_1,A_2):\quad &\{\gamma_2\},\left\{\gamma_{[1,2]}\right\},\{\gamma_1\}
\\
(A_1,A_3):\quad 
&\{\gamma_2\},\left\{\gamma_{[1,2]},\gamma_{[2,3]}\right\},\left\{\gamma_{[1,3]}\right\},\{\gamma_1,\gamma_3\}
\\
(A_1,A_4):\quad &\{\gamma_2,\gamma_4\},\left\{\gamma_{[1,2]},\gamma_{[2,4]}\right\},\left\{\gamma_{[1,4]},\gamma_{[2,3]}\right\},\left\{\gamma_{[3,4]},\gamma_{[1,3]}\right\},\left\{\gamma_1,\gamma_3\right\}
\\
(A_1,A_5):\quad &\{\gamma_2,\gamma_4\},\{\gamma_{[1,2]},\gamma_{[2,4]},\gamma_{[4,5]}\},\{\gamma_{[1,4]},\gamma_{[2,5]}\},\{\gamma_{[3,4]},\gamma_{[1,5]},\gamma_{[2,3]}\},\{\gamma_{[3,5]},\gamma_{[1,3]}\},\{\gamma_5,\gamma_3,\gamma_1\}
\\
(A_1,A_6):\quad &\{\gamma_2,\gamma_4,\gamma_6\},\{\gamma_{[1,2]},\gamma_{[2,4]},\gamma_{[4,6]}\},\{\gamma_{[1,4]},\gamma_{[2,6]},\gamma_{[4,5]}\},\{\gamma_{[3,4]},\gamma_{[1,6]},\gamma_{[2,5]}\},
\\
&\{\gamma_{[3,6]},\gamma_{[1,5]},\gamma_{[2,3]}\},\{\gamma_{[5,6]},\gamma_{[3,5]},\gamma_{[1,3]}\},\{\gamma_{5},\gamma_3,\gamma_1\}
\end{eqsp}
The BPS particles with charges in the curly brackets $\{\cdot\}$ are local with each other. For all $n$, particles with charges $\gamma_{[a,b]}$ for all $a\leq b$ appears. These correspond precisely to the positive roots $\alpha_{[a,b]}$ defined similarly of $A_n$.
\subsubsection{$(A_1,D_n)$ theory}
\begin{figure}[H]
    \centering
\begin{adjustbox}{width=0.9\textwidth}
\begin{tikzcd}
	& {\text{Step 0}} &&& \begin{array}{c} \text{Step 1}\\\text{Mutated at }\gamma_2 \end{array} & \\
	&& {\gamma_4} &&& {\gamma_{2}+\gamma_4} \\
	{\gamma_1} & {\gamma_2} && {\gamma_{[1,2]}} & {-\gamma_2} \\
	&& {\gamma_3} &&& {\gamma_{[2,3]}} \\
	& \begin{array}{c} \text{Step 2}\\\text{Mutated at }\gamma_{[1,2]} \end{array} &&& \begin{array}{c} \text{Step 2}\\\text{Mutated at }\gamma_2+\gamma_4 \end{array} \\
	&& {\gamma_2+\gamma_4} &&& {-\gamma_2-\gamma_4} \\
	{-\gamma_{[1,2]}} & {\gamma_1} && {-\gamma_{[1,2]}} & {\gamma_{[1,2]}+\gamma_4} \\
	&& {\gamma_{[2,3]}} &&& {\gamma_{[2,3]}} \\
	& \begin{array}{c} \text{Step 2}\\\text{Mutated at }\gamma_{[2,3]} \end{array} &&& \begin{array}{c} \text{Step 3}\\\text{Mutated at }\gamma_{[1,4]}+\gamma_2 \end{array} \\
	&& {-\gamma_2-\gamma_4} &&& {\gamma_{[1,3]}} \\
	{-\gamma_{[1,2]}} & {\gamma_{[1,4]}+\gamma_2} && {\gamma_{[2,4]}} & {-\gamma_{[1,4]}-\gamma_2} \\
	&& {-\gamma_{[2,3]}} &&& {\gamma_{[1,2]}+\gamma_4} \\
	& \begin{array}{c} \text{Step 4}\\\text{Mutated at }\gamma_{[2,4]} \end{array} &&& \begin{array}{c} \text{Step 4}\\\text{Mutated at }\gamma_{[1,3]} \end{array} \\
	&& {\gamma_{[1,3]}} &&& {-\gamma_{[1,3]}} \\
	{-\gamma_{[2,4]}} & {-\gamma_{[1,2]}} && {-\gamma_{[2,4]}} & {\gamma_3} \\
	&& {\gamma_{[1,2]}+\gamma_4} &&& {\gamma_{[1,2]}+\gamma_4} \\
	& \begin{array}{c} \text{Step 4}\\\text{Mutated at }\gamma_{[1,2]}+\gamma_4 \end{array} &&& \begin{array}{c} \text{Step 5}\\\text{Mutated at }\gamma_{[1,4]} \end{array} \\
	&& {-\gamma_{[1,3]}} &&& {\gamma_4} \\
	{-\gamma_{[2,4]}} & {\gamma_{[1,4]}} && {\gamma_1} & {-\gamma_{[1,4]}} \\
	&& {-\gamma_{[1,2]}-\gamma_4} &&& {\gamma_3} \\
	& \begin{array}{c} \text{Step 6}\\\text{Mutated at }\gamma_1,\gamma_3,\gamma_4 \end{array} \\
	&& {-\gamma_4} \\
	{-\gamma_1} & {-\gamma_2} \\
	&& {-\gamma_3}
	\arrow[from=2-3, to=3-2]
	\arrow[from=3-1, to=3-2]
	\arrow[from=3-5, to=2-6]
	\arrow[from=3-5, to=3-4]
	\arrow[from=3-5, to=4-6]
	\arrow[from=4-3, to=3-2]
	\arrow[from=6-6, to=7-5]
	\arrow[from=7-1, to=7-2]
	\arrow[from=7-2, to=6-3]
	\arrow[from=7-2, to=8-3]
	\arrow[from=7-4, to=7-5]
	\arrow[from=7-5, to=8-6]
	\arrow[from=10-3, to=11-2]
	\arrow[from=11-1, to=11-2]
	\arrow[from=11-5, to=10-6]
	\arrow[from=11-5, to=11-4]
	\arrow[from=11-5, to=12-6]
	\arrow[from=12-3, to=11-2]
	\arrow[from=14-6, to=15-5]
	\arrow[from=15-1, to=15-2]
	\arrow[from=15-2, to=14-3]
	\arrow[from=15-2, to=16-3]
	\arrow[from=15-4, to=15-5]
	\arrow[from=15-5, to=16-6]
	\arrow[from=18-3, to=19-2]
	\arrow[from=19-1, to=19-2]
	\arrow[from=19-5, to=18-6]
	\arrow[from=19-5, to=19-4]
	\arrow[from=19-5, to=20-6]
	\arrow[from=20-3, to=19-2]
	\arrow[from=22-3, to=23-2]
	\arrow[from=23-1, to=23-2]
	\arrow[from=24-3, to=23-2]
\end{tikzcd}    
\end{adjustbox}    
    \caption{Coxeter mutation of a source/sink quiver of the $(A_1,D_4)$ theory.}
\label{fig:D_4_mutation}
\end{figure}
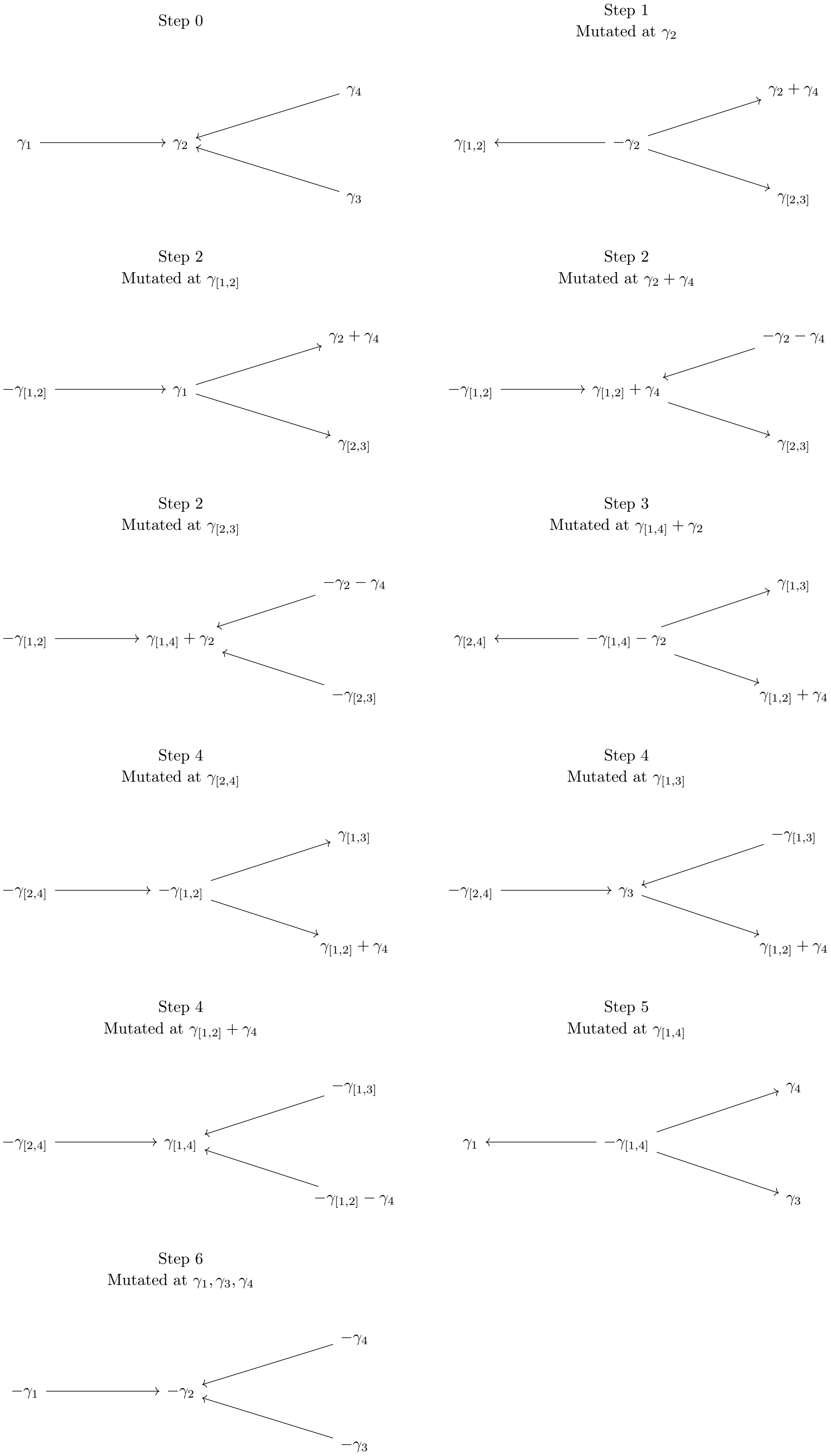

We can again use Proposition \ref{prop:cox_chamber} to determine the charges of BPS particles in the Coxeter chamber of $(A_1,D_n)$ theory. The Coxeter number of $D_{2n+1}$ is $2n$ and that of $D_{2n+2}$ is $4n+2$. So it takes many steps to get to the Coxeter chamber.  We demonstrate this explicitly for $(A_1,D_4)$ theory in \autoref{fig:D_4_mutation} which takes 6 steps. %
We list the BPS particles in the Coxeter chamber for $n=4,5,6$ in the increasing order of the phase of the central charge: 
\begin{eqsp}
(A_1,D_4):\quad &\{\gamma_2\},\{\gamma_{[1,2]},\gamma_{[2,3]},\gamma_{2}+\gamma_4\},\{\gamma_{[1,4]}+\gamma_2\},\{\gamma_{[2,4]},\gamma_{[1,2]}+\gamma_4,\gamma_{[1,3]}\},\{\gamma_{[1,4]}\},\{\gamma_1,\gamma_3,\gamma_4\} 
\\
(A_1,D_5):\quad & \{\gamma_2,\gamma_4,\gamma_5\},\{\gamma_{[1,2]},\gamma_{[2,5]}\},\{\gamma_{[1,5]},\gamma_{2}+\gamma_3+\gamma_5,\gamma_{[2,4]}\},\{\gamma_{[3,5]},\gamma_{[1,5]}+\gamma_{[2,3]}\},
\\
&\{\gamma_{[2,5]}+\gamma_3,\gamma_{[1,4]},\gamma_{[1,3]}+\gamma_5\},\{\gamma_{[2,3]},\gamma_{[1,5]}+\gamma_3\},\{\gamma_{[1,3]},\gamma_3+\gamma_5,\gamma_{[3,4]}\},\{\gamma_1,\gamma_3\}
\\
(A_1,D_6):\quad & \{\gamma_2,\gamma_4\},\{\gamma_{[1,2]},\gamma_{[2,4]},\gamma_{[4,5]},\gamma_4+\gamma_6\},\{\gamma_{[1,4]},\gamma_{[2,6]}+\gamma_4\},
\\
&\{\gamma_{[3,4]},\gamma_{[1,6]}+\gamma_4,\gamma_{[2,4]}+\gamma_6,\gamma_{[2,4]}+\gamma_5\},\{\gamma_{[3,6]}+\gamma_4,\gamma_{[1,6]}+\gamma_{[2,4]}\},
\\
&\{\gamma_{[4,6]},\gamma_{[2,6]}+\gamma_{[3,4]},\gamma_{[1,4]}+\gamma_5,\gamma_{[1,4]}+\gamma_6\},
\{\gamma_{[2,4]}+\gamma_{[5,6]},\gamma_{[1,6]}+\gamma_{[3,4]}\},
\\
&\{\gamma_{[2,3]},\gamma_{[1,4]}+\gamma_{[5,6]},\gamma_3+\gamma_4+\gamma_6,\gamma_{[3,5]}\},\{\gamma_{[1,3]},\gamma_{[3,6]}\},
\{\gamma_1,\gamma_3,\gamma_5,\gamma_6\}
\end{eqsp}
\subsubsection{$(A_1,E_{6,7,8})$ theory}
For $(A_1,E_{6,7})$ theories, we will not use the Coxeter chamber since the number of BPS particles which is equal to the number of positive roots in the Coxeter chamber is large. We will instead find the BPS spectrum in chambers with low number BPS particles. 
\begin{enumerate}
    \item $(A_1,E_6)$ theory: we consider the chamber with 9 states. The charges of these 9 BPS particles in increasing order of the phase is 
\begin{eqsp}\label{eq:9-state_cham_E6}
\gamma_1,\gamma_2,\gamma_{[2,3]},\gamma_4,\gamma_{[3,4]},\gamma_3,\gamma_{[4,5]},\gamma_5,\gamma_6~.
\end{eqsp}
The chamber with this BPS spectrum is obtained from the source/sink chamber by mutating the source/sink quiver at the nodes in \autoref{eq:9-state_cham_E6}.
\item $(A_1,E_7)$ theory: we consider the chamber with 11 states. The charges of these 11 BPS particles in increasing order of the phase is 
\begin{eqsp}\label{eq:9-state_cham_E7}
\gamma_1,\ \ \gamma_2,\ \ \gamma_2+\gamma_3,\ \ \gamma_3,\ \ \gamma_4,\ \ \gamma_6,\ \ \gamma_4+\gamma_5+\gamma_6,\ \ \gamma_5+\gamma_6,\ \ \gamma_4+\gamma_5,\ \ \gamma_5,\ \ \gamma_7~ .
\end{eqsp}
The chamber with this BPS spectrum is obtained from the source/sink chamber by mutating the source/sink quiver at the nodes in \autoref{eq:9-state_cham_E7}. 
\item $(A_1,E_8)$ theory: we consider the chamber with 11 states. The charges of these 11 BPS particles in increasing order of the phase is 
\begin{eqsp}\label{eq:9-state_cham_E8}
\gamma_1,\ \gamma_2,\ \gamma_2+\gamma_3,\ \gamma_3,\ \gamma_4,\ \gamma_4+\gamma_5,\ \gamma_5,\ \gamma_6,\ \gamma_6+\gamma_7,\ \gamma_7,\ \gamma_8 ~.
\end{eqsp}
The chamber with this BPS spectrum is obtained from the source/sink chamber by mutating the source/sink quiver at the nodes in \autoref{eq:9-state_cham_E8}. 
\end{enumerate}

\section{Refinement of the KS Operator}\label{sec:KS_refine}
In this section, we describe the refinement proposed in \cite{Andrews:2025tko} in a chamber of the moduli space obtained from the source/sink chamber by the mutation method. Let $\Gamma$ be the electromagnetic charge lattice.
The \textit{protected spin character} (PSC), denoted by $\Omega(\gamma,y;u)$, captures spectrum of the one-particle BPS states with charge $\gamma$ at a given point $u$ on the Coulomb branch \cite{Gaiotto:2010be}:
\begin{eqsp}
\Omega(\gamma,y;u):=\mathrm{Tr}_{\CH_{\text{int}}^\gamma}(-1)^{R}y^{J+R}=\sum_{n\in\mathbb{Z}}\Omega_n(\gamma;u)y^n~,
\end{eqsp}
where $\CH^{\gamma}_{\mathrm{int}}$ is the internal Hilbert space of the BPS particle with charge $\gamma$, $J$ is the generator of the Cartan subalgebra of the little group SU(2) of the Lorentz group SO(1,3) and $R$ is the Cartan generator of the SU(2) R-symmetry group. Let $\CA$ denote the quantum torus algebra associated to $\Gamma$ with generators $\{X_\gamma:\gamma\in\Gamma\}$ satisfying 
\begin{eqsp}
    X_\gamma X_{\gamma'}=q^{\frac{1}{2}\langle\gamma,\gamma'\rangle}X_{\gamma+\gamma'}~.
\end{eqsp}
We can capture the BPS spectrum of one-particle BPS states with charge $\gamma$ using the following element of $\CA$:
\begin{eqsp}\label{eq:U_gamma_def}
    U_\gamma:=\prod_{n \in \mathbb{Z}} E_q\left((-1)^n q^{n / 2} X_\gamma\right)^{(-1)^n \Omega_n(\gamma;u)}~,
\end{eqsp}
where $E_q(X)$ is the quantum dilogarithm
\begin{eqsp}\label{eq:Eq(z)_def}
    E_q(z):=\prod_{i=0}^{\infty}\left(1+q^{i+\frac{1}{2}} z\right)^{-1}=\sum_{n=0}^{\infty} \frac{\left(-q^{\frac{1}{2}} z\right)^n}{(q)_n}~.
\end{eqsp}
Fix $\vartheta$ and define the unrefined half-KS operator $\CO^{\vartheta}_\pm$ by 
\begin{eqsp}
    \CO^{\vartheta}_+(q)=\prod^{\curvearrowright}_{\substack{\gamma\in\Gamma\\\text{Arg}\,Z_\gamma\in[\vartheta,\vartheta+\pi)}}U_\gamma~,\quad \CO^{\vartheta}_-(q)=\prod^{\curvearrowright}_{\substack{\gamma\in\Gamma\\\text{Arg}\,Z_\gamma\in[\vartheta+\pi,\vartheta+2\pi)}}U_\gamma~,
\end{eqsp}
where $U_\gamma$ is as usual defined in terms of the quantum dilogarithm and the coefficients of the PSC. The unrefined KS operator is simply the product $\CO(q)=\CO^{\vartheta}_-(q)\CO^{\vartheta}_+(q)$.
\par 
Let $N=\{1,\dots,2r+f\}$ be the set of nodes of the BPS quiver. Let us write $N=E\sqcup M$ where $E,M$ are choices satisfying the following rules:
\begin{enumerate}
    \item In a 
    \footnote{Give a chamber whose BPS quiver $\CQ$ has only sources and sinks, there is another BPS quiver $\CQ^{\rm op}$ mutation equivalent to $\CQ$ whose nodes and arrows are the same as $\CQ$ but all arrows are reversed. The prescription here makes a choice of one of these source/sink quivers.}
    source/sink chamber the nodes in $E$ and $M$ are individually mutually local, i.e., $\langle\gamma_i,\gamma_j\rangle=0$ for any $i,j\in E$ or $i,j\in M$. More simply, there should not be any arrows between two nodes of $E$ or $M$.
    \item $|M|\leq |E|$. 
    \item If there is a node with valency greater than 2 then it must be in $M$.
\end{enumerate}
For $(A_1,\mf g)$ this fixes $E,M$ uniquely. 
Let  $\mu:\Gamma\to\IZ$ be a linear functional defined by 
\begin{eqsp}
    \mu(\gamma)=\sum_{i\in E}n_i~,\quad \gamma=\sum_{i\in N}n_i\gamma_i\in\Gamma~.
\end{eqsp}
For each nonzero complex parameter $T$, we define an automorphism of the quantum torus algebra 
\begin{eqsp}\label{eq:twist_op_def}
    \sigma_{\mu,T}:\CA &\longrightarrow \CA
    \\
    X_\gamma&\longmapsto T^{\mu(\gamma)/2}X_\gamma~.
\end{eqsp}
$\sigma_{\mu,T}$ preserves the algebra structure since
\begin{eqsp}
   \sigma_{\mu,T}(X_\gamma) \sigma_{\mu,T}(X_{\gamma'})=T^{\mu(\gamma)/2}T^{\mu(\gamma')/2}X_{\gamma}X_{\gamma'}&=q^{\frac{1}{2}\langle\gamma,\gamma'\rangle}T^{\mu(\gamma+\gamma')/2}X_{\gamma+\gamma'}\\&=q^{\frac{1}{2}\langle\gamma,\gamma'\rangle}\sigma_{\mu,T}(X_{\gamma+\gamma'})
   \\
   &=\sigma_{\mu,T}(X_\gamma X_{\gamma'})~. 
\end{eqsp}
One can also show that 
\begin{eqsp}
    \sigma_{\mu,T}(\prod_{\gamma\in I}E_q(X_\gamma))=\prod_{\gamma\in I}E_q(\sigma_{\mu,T}(X_\gamma))~,
\end{eqsp}
for any subset $I\subseteq \Gamma$.
We call $\sigma_{\mu,T
}$ the \textit{twist operator}. 
Next, define the \textit{dressing operator} 
\begin{eqsp}\label{eq:CD_T_def}
\CD_T:\CA&\longrightarrow\CA 
\\
X_{\gamma}&\longmapsto \prod_{j\in M}\frac{(q;q)_{|n_j|}}{(qT;q)_{|n_j|}}X_{\gamma}~,\quad \gamma=\sum_{i\in N}n_i\gamma_i\in \Gamma~.
\end{eqsp}
The action of $\CD_T$ on products of $X_\gamma$'s is defined by first using the quantum torus algebra to express the product as a single $X_\gamma$ and then using \autoref{eq:CD_T_def}.
%
Let $C_{\pm}$ denote the positive and negative half cones of the charge lattice:
\begin{eqsp}
    C_{\pm}:=\left\{\gamma\in\Gamma:\sum_{i\in N}n_i\gamma_i,n_i\in \IZ_{\pm}\right\}~.
\end{eqsp}
The refinement is defined as follows: choose $\vartheta_{\mr{ss}}$ such that 
\begin{eqsp}
 \{\text{Arg}\,Z_\gamma:\gamma\in C_+\}\subset[\vartheta_{\mr{ss}},\vartheta_{\mr{ss}}+\pi)~,\quad \{\text{Arg}\,Z_\gamma:\gamma\in C_-\}\subset[\vartheta_{\mr{ss}}+\pi,\vartheta_{\mr{ss}}+2\pi)~.   
\end{eqsp}
Then we define the refined KS operator in any chamber by 
\begin{eqsp}\label{eq:refined_KS}
 \CO(q,T):=\CD_T(\sigma_{\mu,T}^{-1}(\CO^{\vartheta_{\mr{ss}}}_-(q)))\sigma_{\mu,T}(\CO^{\vartheta_{\mr{ss}}}_+(q))~.   
\end{eqsp}
Let us first prove that it reduces to the refinement proposed in \cite{Andrews:2025tko} in the source/sink chamber given by the figures in \cite{Cordova:2015nma,Andrews:2025tko}. We can check that Rules 1 -- 3 are consistent with the source/sink rules of \cite{Andrews:2025tko}.
The twist operator $\sigma_{\mu,T}$ leaves the sink nodes invariant and at a source node, the effect on the quantum dilogarithm is 
\begin{eqsp}
    E_{q}(\sigma_{\mu,T}(X_\gamma))=E_{q,T}(X_\gamma)~,\quad \gamma=\text{source}~,
\end{eqsp}
where 
\begin{eqsp}\label{eq:Eqt_def}
        E_{q,T}(X_\gamma)&=\sum_{n=0}^\infty\frac{(-(qT)^{\frac{1}{2}}X_\gamma)^n}{(q)_n},\\\widetilde{E}_{q,T}(X_\gamma)&=\sum_{n=0}^\infty\frac{(-q^{\frac{1}{2}}X_\gamma)^n}{(qT)_n}~,
    \end{eqsp}
are the refinements from \cite{Andrews:2025tko}.
This gives
\begin{eqsp}
\sigma_{\mu,T}(\CO^{\vartheta_{\mr{ss}}}_+(q))=\prod_{\gamma\in\text{source}}E_{q,T}(X_\gamma)\prod_{\gamma\in\text{sink}}E_{q}(X_\gamma)~.
\end{eqsp}
We need to carefully examine the effect of the dressing operator on the quantum dilogarithm associated to a sink node. For a sink node $\gamma$, we have 
\begin{eqsp}
    \CD_T(E_{q}(X_{-\gamma}))&=\sum_{n=0}^{\infty}\frac{(-q^{\frac{1}{2}})^{n}}{(q;q)_n}\CD_T(X_{-\gamma}^n)=\sum_{n=0}^{\infty}\frac{(-q^{\frac{1}{2}})^{n}}{(q;q)_n}\CD_T(X_{-n\gamma})\\&=\sum_{n=0}^{\infty}\frac{(-q^{\frac{1}{2}})^{n}}{(q;q)_n}\frac{(q;q)_n}{(qT;q)_n}X_{-n\gamma}=\wt{E}_{q,T}(X_{-\gamma})~.
\end{eqsp}
Moreover, for \textit{distinct} sink nodes $\gamma_1, \gamma_2,\dots,\gamma_k$ it is easy to see that 
\begin{eqsp}
\CD_T(\prod_{i=1}^{k}E_{q}(X_{\gamma_i}))=\prod_{i=1}^k\CD_T(E_{q}(X_{\gamma_i}))=\prod_{i=1}^k\wt E_{q,T}(X_{\gamma_i})~.
\end{eqsp}
Thus we get 
\begin{eqsp}
    \CD_T(\sigma_{\mu,T}^{-1}(\CO^{\vartheta_{\mr{ss}}}_-(q)))=\prod_{\gamma\in\text{source}}E_{q,T}(X_\gamma)\prod_{\gamma\in\text{sink}}\wt E_{q,T}(X_\gamma)~.
\end{eqsp}
This reproduces the refinement in \cite{Andrews:2025tko}. Let us now formulate a weaker version of the wall-crossing formula associated to $\CO(q,T)$. To formulate the statement, it will be useful to introduce the dependence of all quantities on the Coulomb branch parameter $u$. The central charge of a BPS particle with charge $\gamma$ will be denoted, as before, by  $Z_u(\gamma)$ and the (refined and unrefined) KS operator will be denoted by $\CO(q,T;u)$. Recall that the \textit{BPS ray} $\ell_\gamma(u)$ of the BPS particle with charge $\gamma\in\Gamma$ is the line connecting 0 to Arg\,$Z_u(\gamma)$. 
\begin{thm}\label{conj:wall_cross_inv}
Let $u_1,u_2$ be two points on the Coulomb branch connected by a path such that no BPS ray enters or leaves the cone $[\vartheta_{\mr{ss}},\vartheta_{\mr{ss}}+\pi)$ along the path. Then $\CO(q,T;u_1)=\CO(q,T;u_2)$. 
\end{thm}
\begin{proof}
Since no BPS ray exits or leaves the half-plane $[\vartheta_{\mr{ss}},\vartheta_{\mr{ss}}+\pi)$, by Kontsevich-Soibelman theorem \cite{Kontsevich:2008fj}, the unrefined half-KS operators $\CO_{\pm}^{\vartheta_{\mr{ss}}}(q;u)$ are invariant along the path. The twist and dressing operators acting on $\CA$ only depend on $\Gamma,E,M$. Thus the refined KS operator is invariant on the path.
\end{proof}
\begin{remark}
From the proof of Theorem \ref{conj:wall_cross_inv}, it is clear that this refinement is not the unique one that we can construct which remains invariant on a path of the form in Theorem \ref{conj:wall_cross_inv}. For any choice of bipartition $N=E\sqcup M$ not necessarily satisfying rules 1 -- 3 above, the refinement constructed using \autoref{eq:refined_KS} is invariant on a path of this kind. Our motivation to consider this refinement stems from the desire to match the trace with the Macdonald index for SCFTs.     
\end{remark}
\subsection{Motivation for the proposal}
The motivation for the conjecture is the following simple observations of refined quantum dilogarithms: 
\begin{enumerate}
    \item\label{it:pentagon1} The functions $E_{q,T}(X_\gamma)$ satisfies the usual pentagon relation
    \begin{eqsp}\label{eq:refined_pentagon1}
        E_{q,T}(X_{\gamma_1})E_{q}(X_{\gamma_2})&=E_{q}(X_{\gamma_2})E_{q,T}(X_{\gamma_1+\gamma_2})E_{q,T}(X_{\gamma_1})~,
        \\
        E_{q}(X_{\gamma_1})E_{q,T}(X_{\gamma_2})&=E_{q,T}(X_{\gamma_2})E_{q,T}(X_{\gamma_1+\gamma_2})E_{q}(X_{\gamma_1})~,
    \end{eqsp}
    for any charges $\gamma_1,\gamma_2$ with $\langle\gamma_1,\gamma_2\rangle=1$.
    \item\label{it:pentagon2} The functions $E_{q,T}(X_\gamma),\wt E_{q,T}(X_\gamma)$ satisfy the following generalization of the pentagon identity: for nodes $1\in E,2\in M$ such that $\langle\gamma_1,\gamma_2\rangle=1$, we have 
    \begin{eqsp}\label{eq:refined_pentagon2}
        E_{q,T}(X_{\gamma_1})\wt E_{q,T}(X_{\gamma_2})=\CD_T\left[E_{q}(X_{\gamma_2})E_{q,T}(X_{\gamma_1+\gamma_2})E_{q,T}(X_{\gamma_1})\right]~.
    \end{eqsp}
\end{enumerate}
\autoref{eq:refined_pentagon1} follows from the usual pentagon identity with the replacement $X_{\gamma_1}\to T^{1/2}X_{\gamma_1}$ and $X_{\gamma_2}\to T^{1/2}X_{\gamma_2}$. To prove \autoref{eq:refined_pentagon2}, we first prove a lemma. 
\begin{lemma}\label{lemma:chamber_change}
For any pair of charges $\gamma_1,\gamma_2$ with $\langle\gamma_1,\gamma_2\rangle=1$, we have 
\begin{eqsp}\label{eq:EqT_tildeEqT_id}
    E_{q,T}(X_{\gamma_1})\wt E_{q,T}(X_{\gamma_2})=\left[\sum_{\ell,m=0}^{\infty}\frac{(q;q)_{\ell+m}}{(qT;q)_{\ell+m}}\frac{(-q^{1/2}X_{\gamma_2})^{\ell}(-(qT)^{1/2}X_{\gamma_1+\gamma_2})^m}{(q;q)_{\ell}(q;q)_m}\right]E_{q,T}(X_{\gamma_1})~.
\end{eqsp}
\end{lemma}
\begin{proof}
We first prove that  
\begin{eqsp}\label{eq:eq:EqT_tildeEqT_id_intermediate}
    E_{q,T}(X_{\gamma_1})X_{\gamma_2}^nE_{q,T}(X_{\gamma_1})^{-1}=X_{\gamma_2}^n(-(qT)^{1/2}X_{\gamma_1};q)_n~.
\end{eqsp}
This is easily proved as follows:
\begin{eqsp}
E_{q,T}(X_{\gamma_1})&X_{\gamma_2}^nE_{q,T}(X_{\gamma_1})^{-1}=\sum_{\ell=0}^\infty\frac{(-(qT)^{1/2}X_{\gamma_1})^{\ell}}{(q;q)_{\ell}}X_{\gamma_2}^{n}\prod_{i=0}^{\infty}\left(1+q^i((qT)^{1/2}X_{\gamma_1})\right)
\\
&=X_{\gamma_2}^n\sum_{\ell=0}^{\infty}q^{\ell n}\frac{(-(qT)^{1/2}X_{\gamma_1})^{\ell}}{(q;q)_{\ell}}\prod_{i=0}^{n-1}\left(1+q^i((qT)^{1/2}X_{\gamma_1})\right)\prod_{i=n}^{\infty}\left(1+q^i((qT)^{1/2}X_{\gamma_1})\right)
\\
&=X_{\gamma_2}^n\sum_{\ell=0}^{\infty}\frac{(-(qT)^{1/2}q^nX_{\gamma_1})^{\ell}}{(q;q)_{\ell}}(-(qT)^{1/2}X_{\gamma_1};q)_n\prod_{i=0}^{\infty}\left(1+q^i((qT)^{1/2}q^nX_{\gamma_1})\right)
\\
&=X_{\gamma_2}^n(-(qT)^{1/2}X_{\gamma_1};q)_n~.
\end{eqsp}
Using \autoref{eq:eq:EqT_tildeEqT_id_intermediate} we have 
\begin{eqsp}
    E_{q,T}(X_{\gamma_1})\wt E_{q,T}(X_{\gamma_2})E_{q,T}(X_{\gamma_1})^{-1}&=\sum_{n=0}^{\infty}\frac{(-q^{1/2})^n}{(qT;q)_n}E_{q,T}(X_{\gamma_1})X_{\gamma_2}^nE_{q,T}(X_{\gamma_1})^{-1}
    \\
    &=\sum_{n=0}^{\infty}\frac{(-q^{1/2}X_{\gamma_2})^n}{(qT;q)_n}(-(qT)^{1/2}X_{\gamma_1};q)_n~.
\end{eqsp}
Now use the $q$-binomial theorem 
\begin{eqsp}
    (z;q)_n=\sum_{m=0}^{n}{n\choose m}_q(-1)^mq^{{m\choose 2}}z^m~,
\end{eqsp}
to get 
\begin{eqsp}
E_{q,T}(X_{\gamma_1})\wt E_{q,T}(X_{\gamma_2})E_{q,T}(X_{\gamma_1})^{-1}&=\sum_{n=0}^{\infty}\sum_{m=0}^n\frac{(-q^{1/2}X_{\gamma_2})^n}{(qT;q)_n}{n\choose m}_qq^{{m\choose 2}}(qT)^{m/2}X_{\gamma_1}^m
\\&=\sum_{n=0}^{\infty}\sum_{m=0}^n\frac{(-q^{1/2})^nX_{\gamma_2}^{n-m}}{(qT;q)_n}{n\choose m}_qq^{{m\choose 2}}(qT)^{m/2}q^{-m^2/2}X_{\gamma_1+\gamma_2}^{m}
\\
&=\sum_{n=0}^{\infty}\sum_{m=0}^n\frac{(-q^{1/2}X_{\gamma_2})^{n-m}}{(qT;q)_n}\frac{(q;q)_n}{(q;q)_m(q;q)_{n-m}}(-(qT)^{1/2})^{m}X_{\gamma_1+\gamma_2}^m
~.    
\end{eqsp}
Put $n-m=\ell$ and replace $n$ by $m+\ell$. This give the sum on the RHS of \autoref{eq:EqT_tildeEqT_id}. 
\end{proof}
\par We now realize that without the dressing factor 
$\frac{(q;q)_{\ell+m}}{(qT;q)_{\ell+m}}$, we have
\begin{eqsp}
    \sum_{\ell,m=0}^{\infty}\frac{(-q^{1/2}X_{\gamma_2})^{\ell}(-(qT)^{1/2}X_{\gamma_1+\gamma_2})^m}{(q;q)_{\ell}(q;q)_m}=E_q(X_{\gamma_2}) E_{q,T}(X_{\gamma_1+\gamma_2})~.
\end{eqsp}
If the node $1\in E$ and $2\in M$ then the dressing operator applied to $X_{\gamma_2}^\ell X_{\gamma_1+\gamma_2}^{m}$ gives precisely the dressing factor $\frac{(q;q)_{\ell+m}}{(qT;q)_{\ell+m}}$. Thus, we can write for $1\in E$ and $2\in M$, 
\begin{eqsp}
    E_{q,T}(X_{\gamma_1})\wt E_{q,T}(X_{\gamma_2})&=\CD_T\left[E_{q}(X_{\gamma_2})E_{q,T}(X_{\gamma_1+\gamma_2})\right]E_{q,T}(X_{\gamma_1})
    \\
    &=\CD_T\left[E_{q}(X_{\gamma_2})E_{q,T}(X_{\gamma_1+\gamma_2})E_{q,T}(X_{\gamma_1})\right]~,
\end{eqsp}
where in the last step we used the fact that $\CD_T$ does not affect nodes from $E$. 
\par 
Observation in \autoref{it:pentagon1} and \autoref{it:pentagon2} lead us to our refinement in other chambers starting from a source/sink chamber.
\section{Demonstration of Theorem \ref{conj:wall_cross_inv}}\label{sec:thm_demons}
In this section, we perform a variety of checks of the conjecture including some nonconformal theories. As a result, we will derive new formulas for Macdonald index of $(A_1,\mathfrak g)$ theories. 
\subsection{$(A_1,\mf g)$ theory}
We will check that the trace of the refined KS operator in the Coxeter chamber and the source/sink chamber is the same. Following the prescription in \autoref{sec:KS_refine}, and using Proposition \ref{prop:cox_chamber} the refined KS operator in the Coxeter chamber is given by 
\begin{eqsp}
    \CO(q,T)=\CD_T(\CO_-(q,T))\CO_+(q,T)~,
\end{eqsp}
where 
\begin{eqsp}
    \CO_\pm(q,T):=\prod_{t=1}^{h(\mf g)}\prod_{\beta\in M(t)}E_q(T^{\mu(\beta)/2}X_{\pm\beta})~,\quad \CD_T(X_{-\gamma})=\prod_{j\in M}\frac{(q;q)_{n_j}}{(qT;q)_{n_j}}X_{-\gamma}~,
\end{eqsp}
where the positive integers $n_j$ are expansion coefficients of $\gamma$ in the source/sink basis:
\begin{eqsp}
\gamma=\sum_{i\in N}n_i\gamma_i~.
\end{eqsp}
We need to introduce dome notations to write the expression for the Macdonald index obtained from this refined KS operator. Let $\Delta^+_{\mf g}$ be the set of positive roots of $\mf g$. Recall from \autoref{eq:pos_root_charge} that there is a 1-1 correspondence between the the set of BPS particles in the Coxeter chamber and positive roots of $\mf g$. We denote this correspondence by $\Delta^+_{\mf g}\ni\alpha\mapsto\gamma_\alpha$.  For a positive root $\alpha\in \Delta^+_{\mf g}$, let $t_\alpha\in\{1,\dots,h(\mf g)\}$ be such that $\gamma_\alpha\in M(t_\alpha)$. For $\bm{n}\in\IN^{|\Delta^+_{\mf g}|}$, 
let $\gamma(\bm{n})$ be the BPS charge 
\begin{eqsp}
    \gamma(\bm{n}):=\sum_{\alpha\in \Delta^+_{\mf g}}n_\alpha\gamma_\alpha~,\quad \bm{n}=\{n_\alpha\}_{\alpha\in \Delta^+_{\mf g}}~.
\end{eqsp}
Also write $\gamma(\bm{n})_i\in\IZ$ for the coefficients of the expansion of $\gamma(\bm{n})$:
\begin{eqsp}
   \gamma(\bm{n})=\sum_{i\in N}\gamma(\bm{n})_i\gamma_i~. 
\end{eqsp}
Then, as a consequence of Theorem \ref{conj:wall_cross_inv}, we have the following conjecture.
\begin{conj}
The Macdonald index of $(A_1,\mf g)$ theories is given by 
\begin{eqsp}
\CI_{\mr{M}}^{\mf g}(q,T)=(q)_\infty^r(qT)_\infty^r\sum_{\substack{\bm{n},\bm{n}'\in\IN^{|\Delta^+_{\mf g}|}\\\gamma(\bm{n})-\gamma(\bm{n}')\in\Gamma_{f}}} T^{\frac{1}{2}\left(\mu(\gamma(\bm{n}))+\mu(\gamma(\bm{n}'))\right)}c(\bm{n})c(\bm{n}')\prod_{j\in M}\frac{(q)_{\gamma(\bm{n})_j}}{(qT)_{\gamma(\bm{n})_j}}\mr{Tr}\,X_{\gamma(\bm{n})-\gamma(\bm{n}')}~,   
\end{eqsp}
where 
\begin{eqsp}
c(\bm{n}):=(-1)^{|\bm{n}|}\,\frac{q^{\frac{1}{2}\left(|\bm{n}|+Q(\bm{n})\right)}}{\prod_{\alpha\in\Delta_{\mf g}^+}(q)_{n_\alpha}}~,
\end{eqsp}
where $r$ is the rank of the theory, 
\begin{eqsp}
    |\bm{n}|:=\sum_{\alpha\in\Delta^+_{\mf g}}n_\alpha~,\quad Q(\bm{n}):=\sum_{\substack{\alpha,\beta\in\Delta^+_{\mf g}\\t_{\alpha}<t_{\beta}}}n_{\alpha} n_{\beta}\langle\gamma_{\alpha},\gamma_{\beta}\rangle~.
\end{eqsp}
\end{conj}
\begin{remark}
The function $c(\bm{n})$ is the same $q$-series one gets while grouping various $X_{\gamma}$ together and has nothing to do with the refinement. 
\end{remark}
The hard part of simplifying this formula is to determine the ordering of the set $\{t_\alpha\}_{\alpha\in\Delta_{\mf g}^+}$ from the mutation method described in Proposition \ref{prop:cox_chamber}. We have already determined this ordering for $\mf g=A_{2,3,4,5,6},D_{4,5,6}$ in \autoref{sec:Coxeter_cham}. We write the resulting formula explicitly after further simplification for some of them:
\begin{align}
\CI_{\mr{M}}^{A_2}(q,T)=(q)_\infty(qT)_\infty \sum_{n_1,n_2\geq 0}T^{n_1}q^{n_1+n_2-n_1n_2}\frac{(q)_{n_2}}{(qT)_{n_2}} \left[\sum_{\ell\geq 0}\frac{(-1)^\ell q^{\binom{\ell}{2}}}{(q)_\ell (q)_{n_1-\ell}(q)_{n_2-\ell}}\right]^{2}~.
\end{align}
This correctly reproduces the Macdonald index of $(A_1,A_2)$ theory. 
This also gives us the combinatorial identity
\begin{eqsp}
   (q)_\infty(qT)_\infty\sum_{n_1,n_2\geq 0}T^{n_1}q^{n_1+n_2-n_1n_2}\frac{(q)_{n_2}}{(qT)_{n_2}} \left[\sum_{\ell\geq 0}\frac{(-1)^\ell q^{\binom{\ell}{2}}}{(q)_\ell (q)_{n_1-\ell}(q)_{n_2-\ell}}\right]^{2}=\sum_{\ell\geq 0}\frac{T^{\ell}q^{\ell^2+\ell}}{(q)_\ell}~. 
\end{eqsp}
Next, we have 
\begin{eqsp}
\mathcal I^{A_3}_{\mr{M}}(q,T,z)=(q)_\infty(qT)_\infty\sum_{\bm{n}=(n_1,n_2,n_3)\in\IN^3}T^{n_1+n_3}\,\frac{(q)_{n_2}}{(qT)_{n_2}}\ \sum_{\ell\in\IZ}\ \,z^{2\ell}\;c^{A_3}(\bm{n})\,c^{A_3}(\bm{n}+(\ell,0,-\ell))~,
\end{eqsp}
where 
\begin{eqsp}
c^{A_3}(\bm{n})=(-1)^{|\bm{n}|}q^{\frac12(|\bm{n}|-n_1n_2-n_2n_3)}\sum_{a,b,c\ge0}\frac{(-1)^{a+b}\,q^{\binom{a+b+c}{2}+\binom{c}{2}}}{(q)_a(q)_b(q)_c\,(q)_{n_1-a-c}(q)_{n_2-a-b-c}(q)_{n_3-b-c}}~.
\end{eqsp}
This correctly reproduces the Macdonald index of $(A_1,A_3)\cong (A_1,D_3)$ theory and we again have the identity
\begin{eqsp}
  \sum_{\bm{n}=(n_1,n_2,n_3)\in\IN^3}T^{n_1+n_3}\,\frac{(q)_{n_2}}{(qT)_{n_2}}\ &\sum_{\ell\geq 0}\ \,z^{2\ell}\;c^{A_3}(\bm{n})\,c^{A_3}(\bm{n}+(\ell,0,-\ell))
  \\
  &=\sum_{\ell_1,\ell_2,\ell_3\geq 0}\frac{T^{\ell_1+\ell_3}q^{\ell_1+\ell_2+\ell_3+\ell_2(\ell_1+\ell_3)}}{(q)_{\ell_1}(q)_{\ell_2}(q)_{\ell_3}(qT)_{\ell_2}}\sum_{k\geq 0}\frac{z^{2(\ell_1-k)}}{(q)_k(q)_{\ell_1+\ell_3-k}} ~. 
\end{eqsp}
We get another identity on comparison with the formula in \cite{Andrews:2025krn}. 
Next, we have 
\begin{eqsp}
    \CI_{\mr{M}}^{A_4}(q,T)=(q)_\infty^2(qT)_\infty^2\sum_{\bm{n}=(n_1,n_2,n_3,n_4)\in\IN^4}T^{n_1+n_3}\frac{(q)_{n_2}(q)_{n_4}}{(qT)_{n_2}(qT)_{n_4}}\left(c^{A_4}(\bm{n})\right)^2~,
\end{eqsp}
where 
\begin{eqsp}
   c^{A_4}(\bm{n})=(-1)^{|\bm{n}|}q^{\frac12(|\bm{n}|-n_1n_2-n_2n_3-n_3n_4)}\sum_{\{n_{ab}\}}\frac{(-1)^{n_{12}+n_{23}+n_{34}+n_{14}}\;q^{\frac12 P_{A_4}(\{n_{ab}\})}\prod_{a=1}^{4}\delta_{n_{aa},\bm{n}_a}}{(q)_{n_{12}}(q)_{n_{23}}(q)_{n_{34}}(q)_{n_{13}}(q)_{n_{24}}(q)_{n_{14}}\,(q)_{n_{11}}(q)_{n_{22}}(q)_{n_{33}}(q)_{n_{44}}}~,
\end{eqsp}
where 
\begin{eqsp}
\begin{aligned}
P_{A_4}(\{n_{ab}\})&=\ n_{12}^2+2n_{13}^2+3n_{14}^2+n_{23}^2+2n_{24}^2+n_{34}^2-n_{12}-2n_{13}-3n_{14}-n_{23}-2n_{24}-n_{34}\\
&+2n_{12}(n_{13}+n_{14}+n_{23}+n_{24})+2n_{13}(2n_{14}+n_{23}+n_{24}+n_{34})+2n_{14}(2n_{23}+2n_{24}+n_{34})
\\
&+2n_{23}(n_{24}+n_{34})+2n_{24}n_{34}.
\end{aligned}
\end{eqsp}
and
\begin{eqsp}
\bm{n}_{1}&=n_1-n_{12}-n_{13}-n_{14},
\\
\bm{n}_{2}&=n_2-n_{12}-n_{13}-n_{14}-n_{23}-n_{24},
\\
\bm{n}_{3}&=n_3-n_{13}-n_{14}-n_{23}-n_{24}-n_{34},
\\
\bm{n}_{4}&=n_4-n_{14}-n_{24}-n_{34}~.
\end{eqsp}
This complicated formula reproduces the Macdonald index of $(A_1,A_4)$ theory and gives another identity:
\begin{eqsp}
    (q)_\infty^2(qT)_\infty^2\sum_{\bm{n}=(n_1,n_2,n_3,n_4)\in\IN^4}T^{n_1+n_3}\frac{(q)_{n_2}(q)_{n_4}}{(qT)_{n_2}(qT)_{n_4}}\left(c^{A_4}(\bm{n})\right)^2=\sum_{\ell_1\ell_2\geq 0}\frac{T^{\ell_1+\ell_2}q^{\ell_1^2+\ell_2^2+\ell_1+\ell_2}}{(q)_{\ell_1-\ell_2}(q)_{\ell_2}}~.
\end{eqsp}
We also have the formula
\begin{eqsp}
    \CI_{\mr{M}}^{D_4}(q,T,x,y)=(q)_\infty(qT)_\infty\sum_{\bm{n},\bm{n}'\in\IN^4}T^{\sum_{j\neq 2}n_j}\frac{(q)_{n_2}}{(qT)_{n_2}}\mr{Tr}\, X_{\gamma(\bm{n})-\gamma(\bm{n}')}c^{D_4}(\bm{n})c^{D_4}(\bm{n}')\delta_{n_2,n_2'}\delta_{\sum_{j\neq 2}n_j,\sum_{j\neq 2}n'_j}~,
\end{eqsp}
where 
\begin{eqsp}
    c^{D_4}(\bm{n})=(-1)^{|\bm{n}|}q^{\frac12(|\bm{n}|-n_2(n_1+n_3+n_4))}\sum_{\{n_{ij}\},\{n_{i\bar j}\}}\frac{(-1)^{n_{1\bar3}+n_{13}+n_{24}+n_{2\bar4}}\,q^{\frac12P_{D_4}(\{n_{ij}\},\{n_{i\bar j}\})}}{\prod_{\ell\in B(\{n_{ij}\},\{n_{i\bar j}\})}(q)_{\ell}\ \prod_{a=1}^4(q)_{\bm{n}_{a}}},
\end{eqsp}
where 
\begin{eqsp}
P_{D_4}(\{n_{ij}\},\{n_{i\bar j}\})&=6n_{12}^2+3n_{13}^2+2n_{14}^2+2n_{1\bar4}^2+2n_{23}^2+n_{1\bar3}^2+n_{24}^2+n_{2\bar4}^2-4n_{12}-3n_{13}-2n_{14}
\\
&-2n_{1\bar4}-2n_{23}-n_{1\bar3}-n_{24}-n_{2\bar4}+2n_{12}(3n_{13}+3n_{14}+2n_{1\bar3}+3n_{1\bar4}+3n_{23}+2n_{24}+2n_{2\bar4})
\\
&+2n_{13}(2n_{14}+n_{1\bar3}+2n_{1\bar4}+2n_{23}+n_{24}+n_{2\bar4})+2n_{14}(n_{1\bar3}+2n_{1\bar4}+2n_{23}+n_{24}+n_{2\bar4})
\\
&+2n_{1\bar3}(n_{1\bar4}+n_{23}+n_{24}+n_{2\bar4})+2n_{1\bar4}(2n_{23}+n_{24}+n_{2\bar4})+2n_{23}(n_{24}+n_{2\bar4})+2n_{24}n_{2\bar4}~,
\\
B(\{n_{ij}\},\{n_{i\bar j}\})&=\{n_{1\bar3},n_{2\bar4},n_{24},n_{12},n_{23},n_{14},n_{1\bar4},n_{13}\}~,
\\
\bm{n}_{1}&=n_1-n_{12}-n_{13}-n_{14}-n_{1\bar3}-n_{1\bar4}~,
\\
\bm{n}_{2}&=n_2-2n_{12}-n_{13}-n_{14}-n_{1\bar3}-n_{1\bar4}-n_{23}-n_{24}-n_{2\bar4}~,
\\
\bm{n}_{1}&=n_3-n_{12}-n_{13}-n_{1\bar4}-n_{23}-n_{2\bar4}~,
\\
\bm{n}_{4}&=n_4-n_{12}-n_{13}-n_{14}-n_{23}-n_{24}~,
\\
\mathrm{Tr}\,X_{\gamma_4-\gamma_3}&=y^2,
\\
\mathrm{Tr}\,X_{\gamma_1-\gamma_3}&=xy~.
\end{eqsp}
We checked on Mathematica that this formula correctly reproduces the Macdonald index of $(A_1,D_4)$ theory. It again leads to an identity on comparison with the formula in \cite{Andrews:2025tko}.
\par 
For $\mf g=E_{6,7,8}$ we will use the alternative chambers described in \autoref{sec:Coxeter_cham} to demonstrate Theorem \ref{conj:wall_cross_inv}. We get the following  formulas: for $E_{6,8}$, we have  
\begin{align}
    \mathcal I_{\mr{M}}^{E_{r}}(q,T)&=(q)^{r/2}_\infty(qT)^{r/2}_\infty\sum_{\bm{n}\in\N^{r}}T^{\sum_{j~\text{even}}n_j}\prod_{j\ \rm odd}\frac{(q)_{n_j}}{(qT)_{n_j}}\,(c^{E_r}(\bm{n}))^2~,
    \\\label{eq:def_cEr_ss}
    c^{E_r}(\bm{n})&=c_{\text{nss}}^{E_r}(\bm{n})c_{\text{ss}}^{E_r}(\bm{n})~,
    \\
    c_{\text{ss}}^{E_r}(\bm{n})&=(-1)^{|\bm{n}|}\frac{q^{\frac{1}{2}\left(|\bm{n}|+\sum_{i<j}b_{ij}^{E_r}n_in_j\right)}}{\prod_{j=1}^{r}(q)_{n_j}}~,
    \\\nonumber
   c_{\text{nss}}^{E_6}(\bm{n})&=\sum_{k_3,k_5,k_7\geq 0}\!\!(-1)^{k_3+k_5+k_7}\,q^{\,\binom{k_3}{2}+\binom{k_5}{2}+\binom{k_7}{2}-k_3k_7+n_4k_3+n_3k_7-n_2n_3-n_3n_4-n_4n_5}\ \\
   &\hspace{2cm}\frac{(q)_{n_2}(q)_{n_3}(q)_{n_4}(q)_{n_5}}{(q)_{k_3}(q)_{k_5}(q)_{k_7}(q)_{n_2-k_3}(q)_{n_3-k_3-k_5}(q)_{n_4-k_5-k_7}(q)_{n_5-k_7}} ,
    \\\nonumber
    c_{\text{nss}}^{E_8}(\bm{n})&=
\sum_{k_3,k_7,k_8,k_9\ge0}(-1)^{k_3+k_8+k_9}\,q^{\binom{k_3}{2}+\binom{k_7+k_8+k_9}{2}+\binom{k_7}{2}-n_2n_3-n_4n_5-n_5n_6}
\\
&\hspace{2cm}\frac{(q)_{n_2}(q)_{n_3}(q)_{n_4}(q)_{n_5}(q)_{n_6}}
{(q)_{k_3}(q)_{n_2-k_3}(q)_{n_3-k_3}\;(q)_{k_7}(q)_{k_8}(q)_{k_9}(q)_{n_4-k_7-k_9}(q)_{n_5-k_7-k_8-k_9}(q)_{n_6-k_7-k_8}}~,
\end{align}
where $b_{ij}^{E_r}$ is the adjacency matrix of the $E_r$ Dynkin diagram. For $E_7$ we get the formula
\begin{eqsp}
\mathcal I^{E_7}_{\mr{M}}(q,T,z)=(q)^3_\infty(qT)^3_\infty\sum_{\bm{n}\in\IN^7}\ \sum_{\ell\ge-\min(n_6,n_7)}^{n_4}T^{\,n_2+n_4+n_6+n_7+\frac{\ell}{2}}\;&\frac{(q)_{n_1}(q)_{n_3}(q)_{n_5}}{(qT)_{n_1}(qT)_{n_3}(qT)_{n_5}}\;
\\
&\times(-z)^{\ell}\;c^{E_7}(\bm{n})\,c^{E_7}(\bm{n}+\ell \bm{n}_{\gamma_f})~,
\end{eqsp}
where 
\begin{eqsp}
c^{E_7}(\bm{n})&=c_{\rm nss}^{E_7}(\bm{n})c_{\rm ss}^{E_7}(\bm{n})
\end{eqsp}
with $c_{\rm ss}^{E_7}(\bm{n})$ is given by the formula \autoref{eq:def_cEr_ss} and 
\begin{eqsp}
c_{\rm nss}^{E_7}(\bm{n})&=
\sum_{k_3,k_7,k_8,k_9\ge0}(-1)^{k_3+k_8+k_9}\,q^{\binom{k_3}{2}+\binom{k_7+k_8+k_9}{2}+\binom{k_7}{2}-k_2k_3-k_4k_5-k_5k_6}
\\
&\hspace{2cm}
\frac{(q)_{k_2}(q)_{k_3}(q)_{k_4}(q)_{k_5}(q)_{k_6}}
{(q)_{k_3}(q)_{k_2-k_3}(q)_{k_3-k_3}\;(q)_{k_7}(q)_{k_8}(q)_{k_9}(q)_{k_4-k_7-k_9}(q)_{k_5-k_7-k_8-k_9}(q)_{k_6-k_7-k_8}}~,
\end{eqsp}
and finally $\bm{n}_{\gamma_f}=(n^f_1,\dots,n^f_7)\in\IZ^7$ is such that $\gamma_f=\sum_{j=1}^7n_j^f\gamma_j$ is the flavor charge. It was verified on Mathematica that this formula correctly reproduces the Macdonald index of $(A_1,E_r)$ theory. 
\subsection{Nonconformal theories}
In this section, we demonstrate Theorem \ref{conj:wall_cross_inv} for some non-conformal Lagrangian theories. Superconformal Lagrangian theories have a matrix integral expression for the superconformal index computed at zero coupling (since the index is preserved under RG flow) \cite{Gadde:2011uv}. 
One often extrapolates the same expression for nonconformal Lagrangian theories and calls it the ``superconformal index'' of the Lagrangian theory. The ``Macdonald index'' of a Lagrangian gauge theory with compact gauge group $G$ and hypermultiplets in representation $R$ of the gauge group and with flavor symmetry group $F$ is given by
\begin{eqsp}
    \CI^{G,R}_{\mr{M}}(q,T;z)=\int [dU]\,\mr{PE}\left[f^{\mr{V}}(q,T)\chi_G(u)+f^{\frac{1}{2}\mr{H}}(q,T)\chi_R(u)\chi_F(z)\right]~,
\end{eqsp}
where $z$ is the flavor fugacity, $[dU]$ is the Haar measure on a maximal torus of $G$ normalized such that the integral over a maximal torus is 1, $\mr{PE}[f(x)]$ is the Plethystic exponential defined as 
\begin{eqsp}
    \mr{PE}[f(x,y,z,w)]=\exp\left[\sum_{n=1}^{\infty}\frac{1}{n}f(x^n,y^n,z^n,w^n)\right]~,
\end{eqsp}
$f^V,f^{\frac{1}{2}\mr{H}}$ are single-letter indices of the vector multiplet and half-hypermultiplet
\begin{eqsp}
    f^{\mr{V}}(q,T)=-\frac{q+qT}{1-q}~,\quad f^{\frac{1}{2}\mr{H}}(q,T)=\frac{\sqrt{qT}}{1-q}~,
\end{eqsp}
and finally, $\chi_{G},\chi_R,\chi_F$ are characters for the adjoint representation of $G$, representation $R$ of $G$ and the defining representation of the flavor group respectively.
\par 
While the Schur index makes sense \cite{DFZ}, the Macdonald index and more generally the full superconformal index does not make sense for nonconformal Lagrangian theories. It was checked in \cite{Cordova:2015nma} for a variety of nonconformal Lagrangian theories that the trace of the KS operator (with the $(q)_\infty^{2r}$ prefactor) computes the Schur index. The immediate question one can ask is: Does the trace of the refined KS operator, if it exists, match with the Macdonald index obtained using the matrix integral? One cannot expect a match since the Macdonald index is not defined for nonconformal theories. Our goal in this section is not to match the trace of the refined KS operator with the Macdonald index, rather we will demonstrate the invariance of the refined KS operator under wall-crossing by computing the trace in two different chambers both of which may not match the the Macdonald index. Interestingly, we will find that for SQED and for the $\text{SU}(2)$ theory with $3$ fundamentals, the trace of the refined KS operator does appear to match the Macdonald index even though the theory is not conformal. The first three examples only test the proposal of \cite{Andrews:2025tko} since the Coulomb branches in these theories have a single chamber.
\subsubsection{Free vector multiplet}
The theory of a $\mr{U(1)}$ free vector multiplet does not have any \tsf{BPS} operators.
Thus the refined KS operator is identity:
\begin{equation}
\CO(q, T)=\mathds{1} ~.
\end{equation}
Thus, the Macdonald index is given by
\begin{equation}
\CI_{\mr{M}}^{\mr{U(1)-vector}}(q, T)=(q)_{\infty}(q T)_{\infty}~ .
\end{equation}
This trivially matches with the Macdonald index of a free vector multiplet. 
\subsubsection{Free hypermultiplet}
For a free hypermultiplet, we have one \tsf{BPS} particle which is the hypermultiplet itself. It has $\mr{Sp(1)} \cong \mr{S U(2)}$ flavor symmetry. Let $z$ be the flavor fugacity. The \tsf{BPS} charge $\gamma$ is a flavor charge and we normalize its trace as
\begin{equation}
\mr{Tr}\left[X_\gamma\right]=-z~ .
\end{equation}
Then the single node is a source node tautologically, and the refined \tsf{KS} operator is given by
\begin{equation}
\CO(q, T)=E_{q, T}\left(X_{-\gamma}\right) E_{q, T}\left(X_\gamma\right)~ .
\end{equation}
We have
\begin{equation}
\mr{Tr}\, \CO(q, T)=E_{q, T}\left(-z^{-1}\right) E_{q, T}(-z)~ .
\end{equation}
Using the definition of $E_{q,T}$, we have
\begin{equation}
\begin{aligned}
& E_{q, T}(-z)=\sum_{n=0}^{\infty} \frac{\left((q T)^{\frac{1}{2}} z\right)^n}{(q)_n}=\exp \left[\sum_{n=1}^{\infty} \frac{1}{n} \frac{(q T)^{\frac{n}{2}}}{1-q^n} z^n\right], \\
& E_{q, T}\left(-z^{-1}\right)=\sum_{n=0}^{\infty} \frac{\left((q T)^{\frac{1}{2}} z\right)^n}{(q)_n}=\exp \left[\sum_{n=1}^{\infty} \frac{1}{n} \frac{(q T)^{\frac{n}{2}}}{1-q^n} z^{-n}\right]~.
\end{aligned}
\end{equation}
Thus
\begin{equation}
\begin{aligned}
\mr{Tr}\, \CO(q, T) & =\exp \left[\sum_{n=1}^{\infty} \frac{1}{n} \frac{(q T)^{\frac{n}{2}}}{1-q^n}\left(z^n+z^{-n}\right)\right] \\
& =\mr{PE}\left[\frac{\sqrt{q T}}{1-q}\left(z+z^{-1}\right)\right]\\&=\mr{P E}\left[f^{\frac{1}{2} \mr{H}}(q, T)\left(z+z^{-1}\right)\right]~.
\end{aligned}
\end{equation}
This agrees with Macdonald index of a free hypermultiplet. 
\subsubsection{QED}
Let us now look at the QED theory which is the theory of a $\mr{U(1)}$-vector multiplet coupled to a hypermultiplet with one unit $\mr{U(1)}$ charge. The only BPS particle is the hypermultiplet whose charge vector we will denote by $\gamma$.
The refined KS operator is given by
\begin{equation}
\CO(q, T)=E_{q, T}\left(X_{-\gamma}\right) E_{q, T}\left(X_\gamma\right)~ .
\end{equation}
The trace is given by
\begin{equation}
\begin{aligned}
\mr{Tr} \,\CO(q, T) & =\sum_{k, \ell=0}^{\infty} \frac{(q T)^{\frac{k}{2}}}{(q)_k} \frac{(q T)^{\frac{\ell}{2}}}{(q)_\ell}(-1)^{k+\ell} \mr{Tr}\left[X_{-\gamma}^k X_\gamma^\ell\right] \\
& =\sum_{k, \ell=0}^{\infty} \frac{(q T)^{\frac{k}{2}}}{(q)_k} \frac{(q T)^{\frac{\ell}{2}}}{(q)_\ell}(-1)^{k+l} \mr{Tr}\left[X_{-k \gamma} X_{\ell \gamma}\right] \\
& =\sum_{k, \ell=0}^{\infty} \frac{(q T)^{\frac{k}{2}}}{(q)_k} \frac{(q T)^{\frac{l}{2}}}{(q)_\ell}(-1)^{k+l} q^{-\frac{\langle k \gamma, \ell \gamma\rangle}{2}} \mr{Tr}\left[X_{(\ell-k) \gamma}\right] \\
& =\sum_{\ell=0}^{\infty} \frac{(q T)^\ell}{(q)_\ell^2}~,
\end{aligned}
\end{equation}
where we used the fact that $\langle\gamma, \gamma\rangle=0$ since $\langle\cdot,\cdot\rangle$ is antisymmetric and $\mr{Tr}\left[X_\gamma\right]=0$. The matrix integral is given by
\begin{equation}
\begin{aligned}
\CI_{\mr{M}}^{\mr{Q E D}}(q, T) & =\int_0^{2 \pi} \frac{d \theta}{2 \pi} \mr{P E}\left[f^{\mr{V}}(q, T)+f^{\frac{1}{2} \mr{H}}(q, T)\left(e^{\im \theta}+e^{-\im \theta}\right)\right] \\
& =(q)_{\infty}(q T)_{\infty} \int_0^{2 \pi} \frac{d \theta}{2 \pi} \exp \left[\sum_{n=1}^{\infty} \frac{1}{n} \frac{(q T)^{\frac{n}{2}}}{1-q^n}\left(e^{\im n \theta}+e^{-\im n \theta}\right)\right] \\
& =(q)_{\infty}(q T)_{\infty} \int_0^{2 \pi} \frac{d \theta}{2 \pi} E_{q, T}\left(-e^{\im \theta}\right) E_{q, T}\left(-e^{-\im \theta}\right) \\
& =(q)_{\infty}(q T)_{\infty} \sum_{k, \ell=0}^{\infty} \frac{(q T)^{\frac{k+\ell}{2}}}{(q)_k(q)_\ell} \int_0^{2 \pi} \frac{d \theta}{2 \pi} e^{\im(-k+\ell) \theta} \\
& =(q)_{\infty}(q T)_{\infty} \sum_{\ell=0}^{\infty} \frac{(q T)^\ell}{(q)_\ell^2}~.
\end{aligned}
\end{equation}
This confirms the conjecture in \cite{Andrews:2025tko}. 
\subsubsection{Pure SU(2) gauge theory}
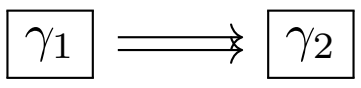
\begin{figure}
    \centering
\begin{tikzcd}
	{\boxed{\gamma_1}} & {\boxed{\gamma_2}}
	\arrow[from=1-1, to=1-2]
	\arrow[shift right, from=1-1, to=1-2]
\end{tikzcd}
    \caption{BPS quiver of pure SU(2) theory in the source/sink (strong coupling chamber).}
    \label{fig:pure_su(2)_ss_quiver}
\end{figure}

We now discuss the first nontrivial demonstration of Theorem \ref{conj:wall_cross_inv} for a nonconformal Lagrangian theory. The source/sink (also called strong coupling) chamber has the quiver shown in Figure \ref{fig:pure_su(2)_ss_quiver}.
The refined KS operator in this chamber is given by 
\begin{eqsp}
    \CO(q,T)=E_{q,T}(X_{-\gamma_1})\widetilde E_{q,T}(X_{-\gamma_2})\cdot E_{q,T}(X_{\gamma_1})E_q(X_{\gamma_2})~.
\end{eqsp}
The trace has been calculated in \cite{Khan:2026omj} (also see \autoref{app:SU(2)_id}):
\begin{eqsp}\label{eq:su(2)_st_coup_trace}
    (q)_\infty(qT)_\infty\mr{Tr}\,\CO(q,T)&=(q)_\infty(qT)_\infty\sum_{\ell_1,\ell_2\geq 0}T^{\ell_1}\frac{q^{\ell_1+\ell_2+2\ell_1\ell_2}}{(q)_{\ell_1}^2(q)_{\ell_2}(qT)_{\ell_2}}
    \\
&=1+q^2T+q^6T^2+q^{12}T^3+\dots
\end{eqsp}
This does not match with the matrix integral formula for the index of the theory. The matrix integral expression is,
\begin{eqsp}
    \CI^{\mr{SU(2)}}_{\mr{M}}(q,T)=\oint \frac{dz}{2\pi iz}\frac{(1-z^2)(1-z^{-2})}{2}\text{PE}\bigg[-\frac{q+qT}{1-q}(z^2+1+z^{-2})\bigg]~,
\end{eqsp}
which expands to
\begin{eqsp}
    \CI^{\mr{SU(2)}}_{\mr{M}}(q,T)=\frac{(q;q)_{\infty}(qT;q)_{\infty}}{2}\oint \frac{dz}{2\pi iz}(1-z^{\pm 2})(qz^{\pm 2};q)_{\infty}(qTz^{\pm 2};q)_{\infty}~.
\end{eqsp}
This evaluates to the following closed form expression
\begin{eqsp}\label{eq:mat_int_pure_SU(2)}
    \CI^{\mr{SU(2)}}_{\mr{M}}(q,T)=(qT;q)_{\infty}\sum_{k,\ell=0}^{\infty}\frac{T^{k+\ell}q^{k^2-k\ell+\ell^2+k}}{(q)_{k}(q)_{\ell}}
\end{eqsp}
The power series expansion of \autoref{eq:mat_int_pure_SU(2)} has the following low-order terms
\begin{eqsp}
   \CI_{\mr{M}}^{\mr{SU(2)}}(q,T)&= 1+q^2T+q^3(T-T^3)+q^4(T-T^3)+q^5(T-T^3)+q^6(T+T^2-T^3)\\
   &+q^7(T+T^2-T^3-T^4)+q^8(T+2T^2-T^3-2T^4)\\ &+q^9(T+2T^2-T^3-3T^4+T^6)+q^{10}(T+3T^2-T^3-4T^4+T^6)+\cdots \\
\end{eqsp}
Nevertheless, in the $T\to 1$ limit, as we show in \autoref{app:SU(2)_id}, we get 
\begin{equation}
    \CI_{\mr{M}}^{\mr{SU(2)}}(q,1)=\sum_{n=0}^{\infty}q^{n(n+1)}=(q)_{\infty}^{2}\sum_{k,\ell=0}^{\infty}\frac{q^{k+\ell+2k\ell}}{(q)_{k}^{2}(q)_{\ell}^{2}}=(q)_\infty^2\mr{Tr}\,\CO(q,1)~.
\end{equation}
Interestingly, as observed in \cite{Khan:2026omj} the two-parameter index above matches with the Hilbert-Poincar\'{e} series of a certain complex on the Poisson vertex algebra of the pure SU(2) theory. Let us now compute the trace in the weak coupling chamber. There are infinitely many BPS states in the weak coupling chamber. Their charges, in the increasing order of their phases is given by \cite{Gaiotto:2009hg} 
\begin{eqsp}
  \gamma_2,\gamma_2+\delta,\gamma_2+2\delta,\dots,\delta, \dots,\gamma_1+2\delta,\gamma_1+\delta,\gamma_1~, 
\end{eqsp}
where $\delta:=\gamma_1+\gamma_2$. The unrefined KS operator is given by 
\begin{eqsp}
    \CO(q)=\CO_-(q)\CO_+(q)~,
\end{eqsp}
where 
\begin{eqsp}
    \CO_+(q)=\left(\prod_{n\geq 0}^{\rightarrow}E_q(X_{\gamma_2+n\delta})\right)U_\delta\left(\prod_{n\geq 0}^{\leftarrow}E_{q}(X_{\gamma_1+n\delta})\right)~,
\end{eqsp}
where the arrow $\rightarrow (\leftarrow)$ means that the product is taken in increasing (decreasing) order. Here $U_\delta$ is defined as in \autoref{eq:U_gamma_def}. The operator $\CO_-(q)$ is defined similarly with product of nonpositive integers and order of product reversed. Since no BPS rays leaves or enters the half-plane determined by the source/sink quiver, we have \cite{Dimofte:2009tm}
\begin{eqsp}
    \left(\prod_{n\geq 0}^{\rightarrow}E_q(X_{\gamma_2+n\delta})\right)U_\delta\left(\prod_{n\geq 0}^{\leftarrow}E_{q}(X_{\gamma_1+n\delta})\right)=E_q(X_{\gamma_1})E_q(X_{\gamma_2})~.
\end{eqsp}
This gives
\begin{eqsp}
    U_\delta=\left(\prod_{n\geq 0}^{\rightarrow}E_q(X_{\gamma_2+n\delta})\right)^{-1}E_q(X_{\gamma_1})E_q(X_{\gamma_2})\left(\prod_{n\geq 0}^{\leftarrow}E_{q}(X_{\gamma_1+n\delta})\right)^{-1}~.
\end{eqsp}
An easier way of determining $U_\delta$ is to note that in the weak coupling chamber, the BPS particle with charge $\delta=\gamma_1+\gamma_2$ has PSC nonvanishing coefficients $\Omega_{\pm1}=1$ \cite{Gaiotto:2009hg,Gaiotto:2010okc}. Thus, we have 
\begin{eqsp}
   U_\delta=E_q(-q^{1/2}X_\delta)^{-1}E_q(-q^{-1/2}X_\delta)^{-1}=(X_\delta;q)_\infty (qX_\delta;q)_\infty~. 
\end{eqsp}
It will be useful to expand $U_\delta$ as follows:
\begin{eqsp}
    U_\delta=(X_\delta;q)_\infty (qX_\delta;q)_\infty&=\sum_{n= 0}^\infty(-1)^n\frac{q^{{n\choose 2}}}{(q)_n}X_\delta^n\sum_{m= 0}^\infty(-1)^m\frac{q^{{m\choose 2}}}{(q)_m}q^mX_\delta^m
    \\
    &=\sum_{\ell=0}^{\infty}(-1)^{\ell}\left(\sum_{\substack{n,m=0\\n+m=\ell}}^\infty\frac{q^{{n\choose 2}+{m+1\choose 2}}}{(q)_n(q)_m}\right)X_\delta^{\ell}
    \\
    &=:\sum_{\ell=0}^{\infty}u_{\ell}X_\delta^\ell~.
\end{eqsp}
Let us also expand 
\begin{eqsp}
    E_{q}(X_{\gamma_2+n\delta})=\sum_{p_n\geq 0}(-1)^{p_n}\frac{q^{\frac{p_n}{2}}}{(q)_{p_n}}X_{\gamma_2+n\delta}^{p_n}~,\quad E_{q}(X_{\gamma_1+n\delta})=\sum_{r_n\geq 0}(-1)^{r_n}\frac{q^{\frac{r_n}{2}}}{(q)_{r_n}}X_{\gamma_1+n\delta}^{r_n}~. 
\end{eqsp}
Next, note that 
\begin{eqsp}
\langle\gamma_2+n\delta,\gamma_2+n'\delta\rangle&=-2(n'-n)~,\quad n<n'~,
\\
\langle\gamma_2+n\delta,\delta\rangle&=-2~,
\\
\langle\delta,\gamma_1+n\delta\rangle&=-2~,
\\
\langle\gamma_2+n\delta,\gamma_1+n'\delta\rangle&=-2(n+n'+1)
\\
\langle\gamma_1+n\delta,\gamma_1+n'\delta\rangle&=-2(n-n')~,\quad n>n'~.
\end{eqsp}
Changing variables to 
\begin{eqsp}\label{eq:ell1_ell2_def}
    \ell_1:=\sum_{n\geq 0}np_n+\ell+\sum_{n\geq 0}(n+1)r_n~,\quad \ell_2:=\sum_{n\geq 0}(n+1)p_n+\ell+\sum_{n\geq 0}nr_n~,
\end{eqsp}
we can write 
\begin{eqsp}
    \left(\prod_{n\geq 0}^{\rightarrow}E_q(X_{\gamma_2+n\delta})\right)U_\delta\left(\prod_{n\geq 0}^{\leftarrow}E_{q}(X_{\gamma_1+n\delta})\right)=\sum_{\ell_1,\ell_2=0}^{\infty}c_{\ell_1,\ell_2}(q)X_{\ell_1\gamma_1+\ell_2\gamma_2}~,
\end{eqsp}
where 
\begin{eqsp}
    c_{\ell_1,\ell_2}(q)=\sum_{\{p_n,r_n\},\ell}(-1)^{|p|+|r|}\,u_\ell\;\frac{q^{\frac{|p|+|r|}{2}-K(p,\ell,r)}}{\prod_n(q;q)_{p_n}\prod_n(q;q)_{r_n}}~,
\end{eqsp}
where in the sum the indices $\{p_n,r_n\},\ell$ satisfy the constraint \autoref{eq:ell1_ell2_def} and
\begin{eqsp}
|p|&=\sum_{n=0}^{\infty} p_n,\ |r|=\sum_{n=0}^\infty r_n~,
\\
K(p,\ell,r)&=\sum_{n<n'}(n'-n)p_np_{n'}+\ell\,|p|+\sum_{n,n'}(n+n'+1)p_nr_{n'}+\ell\,|r|+\sum_{n>n'}(n-n')r_nr_{n'}~.
\end{eqsp}
%
Note that for fixed $\ell_1,\ell_2$ the sum defining $c_{\ell_1,\ell_2}(q)$ is a finite sum and hence is calculable.
We can now determine the refined KS operator. According to our prescription, we have 
\begin{eqsp}
   \CO(q,T)&= \sum_{\ell_1,\ell_2=0}^{\infty}c_{\ell_1,\ell_2}(q)\CD_T(\sigma_{\mu,T}^{-1}(X_{-\ell_1\gamma_1-\ell_2\gamma_2})\sum_{m_1,m_2=0}^{\infty}c_{m_1,m_2}(q)\sigma_{\mu,T}(X_{m_1\gamma_1+m_2\gamma_2}))
   \\
   &=\sum_{\ell_1,\ell_2=0}^{\infty}\sum_{m_1,m_2=0}^{\infty}c_{\ell_1,\ell_2}(q)c_{m_1,m_2}(q)T^{\frac{1}{2}(\ell_1+m_1)}\frac{(q;q)_{\ell_2}}{(qT;q)_{\ell_2}}X_{-\ell_1\gamma_1-\ell_2\gamma_2}X_{m_1\gamma_1+m_2\gamma_2}~.
\end{eqsp}
The trace is thus given by
\begin{eqsp}
(q)_\infty(qT)_\infty\mr{Tr}\,\CO(q,T)&=(q)_\infty(qT)_\infty\sum_{\ell_1,\ell_2=0}^{\infty}T^{\ell_1}c^2_{\ell_1,\ell_2}(q)\frac{(q;q)_{\ell_2}}{(qT;q)_{\ell_2}}
\\
&=1+q^2T+q^6T^2+q^{12}T^3+\dots~,
\end{eqsp}
which matches with the trace \autoref{eq:su(2)_st_coup_trace} in the strong coupling chamber. 
\subsubsection{SU(2)~$N_f=2$ Theory}
\begin{figure}
    \centering
    \begin{tikzcd}
	& {\boxed{\gamma_1}} & \\
	{\boxed{\gamma_2}} && {\boxed{\gamma_4}} \\
	& {\boxed{\gamma_3}}
	\arrow[from=1-2, to=2-1]
	\arrow[from=1-2, to=2-3]
	\arrow[from=3-2, to=2-1]
	\arrow[from=3-2, to=2-3]
\end{tikzcd}
    \caption{BPS quiver in the source/sink chamber of the SU(2) $N_f=2$ theory}
    \label{fig:Nf=2}
\end{figure}
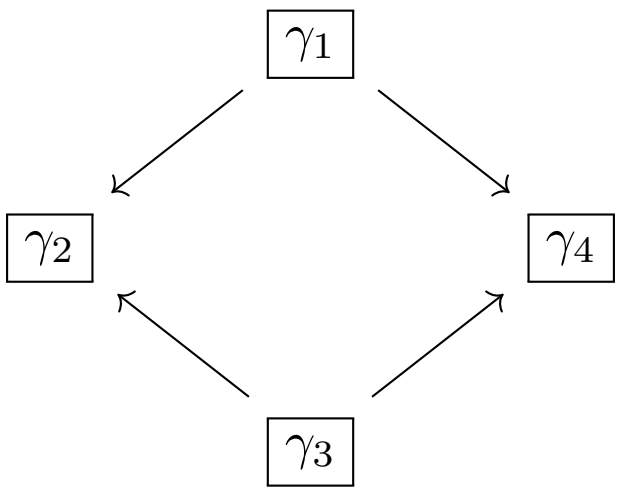

The source/sink chamber of $N_f=2$ theory is shown in Figure \ref{fig:Nf=2}.
The refined KS operator in the source/sink chamber is given by 
\begin{eqsp}
    \CO(q,T)=\ET(X_{-\gamma_1})\ET(X_{-\gamma_3})\,\Et(X_{-\gamma_2})\Et(X_{-\gamma_4})\ET(X_{\gamma_1})\ET(X_{\gamma_3})\,\E(X_{\gamma_2})\E(X_{\gamma_4})~.
\end{eqsp}
The flavour charges are given by 
\begin{eqsp}
    \gamma_3-\gamma_1,\quad \gamma_4-\gamma_2~,
\end{eqsp}
and we define flavour fugacities as in \cite{Cordova:2015nma}:
\begin{eqsp}
w_1=\mathrm{Tr}\,X_{\gamma_3-\gamma_1}~,\quad w_2=\mathrm{Tr}\,X_{\gamma_4-\gamma_2}~.
\end{eqsp}
The trace can be computed easily and gives 
\begin{eqsp}\label{eq:Nf=2_trace_ss}
(q)_\infty(qT)_\infty\mr{Tr}\,\CO(q,T)&=1+\big[\chi_{\textbf{3}}(w_2)+T\chi_{\textbf{3}}(w_1)\big]q
+\big[\chi_{\textbf{5}}(w_2)+\chi_{\textbf{3}}(w_2)+T\big(\chi_{\textbf{3}}(w_1)+1\big)\\
&+T^2\chi_{\textbf{5}}(w_1)\big]q^2+\big[\chi_\textbf{7}(w_2)+\chi_{\textbf{5}}(w_2)+\chi_{\textbf{3}}(w_2)+T\big(\chi_{\textbf{3}}(w_1)+1\big)\big(\chi_{\textbf{3}}(w_2)+1\big)+
\\
&T^2\big(\chi_{\textbf{5}}(w_1)+\chi_{\textbf{3}}(w_1)\big)+T^3\chi_{\textbf{7}}(w_1)\big]q^3+\dots,
\end{eqsp}
where $\chi_{\textbf{d}}(z)$ is the SU(2)-character in the $d$-dimensional representation. This trace does not agree with the matrix integral formula for the index, which gives 
\begin{eqsp}
    \CI^{\mr{SU(2)},N_f=2}_{\mr{M}}(q,T)=&1+6qT+q^2(7T+10T^2)+q^3(7T+25T^2+14T^3)+\\
    &q^4(7T+52T^2+24T^3+18T^4)+q^5(7T+73T^2+84T^3+32T^4+22T^5)+\\
    &q^6(7T+101T^2+174T^3+74T^4+40T^5+26T^6)+\cdots 
\end{eqsp}
In the Schur limit, this leads to,
\begin{eqsp}\label{SchurA1+2F}
    \CI^{\mr{SU(2)},N_f=2}_{\mr{S}}(q)=&1+6q+17q^2+46q^3+101q^4+218q^5+422q^6+\cdots 
\end{eqsp}
while the ``Hall-Littlewood" limit $qT\to t$, $q\to 0$ gives us two cones $\mathbb{C}^2/\mathbb{Z}_2$ glued at the origin, as expected for $\text{so}(4)\cong\text{su}(2)\times\text{su}(2)$. \\
We now consider another  finite chamber with 8 BPS particles listed in \autoref{tab:Nf=2_27_chamber}. 
\begin{table}[]
    \centering
    \begin{tabular}{|c|c|}
    \hline
         \text{No. of BPS particles} & \text{BPS charges}\\\hline 
        5 & $\gamma_1,\gamma_4,\gamma_3+\gamma_4,\gamma_3,\gamma_2$
        \\
        6 & $\gamma_1,\gamma_4,\gamma_3+\gamma_4,\gamma_2,\gamma_2+\gamma_3,\gamma_3$ \\
        8 & $\gamma_4,\ \gamma_3+\gamma_4,\ \gamma_1+\gamma_4,\ \gamma_1+\gamma_3+\gamma_4,\ \gamma_3,\ \gamma_2,\ \gamma_1+\gamma_2,\ \gamma_1$ \\
        8 & $\gamma_2,\ \gamma_1+\gamma_2,\ \gamma_1,\ \gamma_4,\ \gamma_2+\gamma_3+\gamma_4,\ \gamma_3+\gamma_4,\ \gamma_2+\gamma_3,\ \gamma_3$\\
         \hline
    \end{tabular}
    \caption{BPS particles and charges in some finite chambers of the SU(2) $N_f=2$ theory. They may be obtained from the source/sink chamber by applying quiver mutation at the charges listed above in the order that they appear.}
    \label{tab:Nf=2_27_chamber}
\end{table}
In any of these chambers, we can verify that the Schur index evaluated using the Cordova-Shao prescription is the same, given by \autoref{SchurA1+2F}. Let us consider the last of these in more detail. This chamber is obtained from the source/sink chamber by mutating at the nodes of the source/sink quiver successively at the nodes in the final case listed in \autoref{tab:Nf=2_27_chamber}. Using our prescription, the refined KS operator in this chamber is given by 
\begin{eqsp}        \CO(q,T)&=\CD_T\Big[E_{q}(X_{-\gamma_2})E_{q,T}(X_{-\gamma_{12}})E_{q,T}(X_{-\gamma_{1}})E_{q}(X_{-\gamma_{4}})E_{q,T}(X_{-\gamma_{234}})E_{q,T}(X_{-\gamma_{34}})E_{q,T}(X_{-\gamma_{23}})\\
        & E_{q,T}(X_{-\gamma_{3}})\Big] E_{q}(X_{\gamma_2})E_{q,T}(X_{\gamma_{12}})E_{q,T}(X_{\gamma_{1}})E_{q}(X_{\gamma_{4}})E_{q,T}(X_{\gamma_{234}})E_{q,T}(X_{\gamma_{34}})E_{q,T}(X_{\gamma_{23}})
        \\
        &\times E_{q,T}(X_{\gamma_{3}})~,
\end{eqsp}
and the trace is given by 
\begin{eqsp}
        (q)_\infty(qT)_\infty\mr{Tr}\,\CO(q,T)&=1+(3+3T)q+(8+4T+5T^2)q^2\\
        &+(15+16T+8T^2+7T^3)q^3+(29+31T+20T^2+12T^3+9T^4)q^4\\
        &+(47+70T+44T^2+30T^3+16T^4+11T^5)q^5+\cdots \\
\end{eqsp}
This matches with the trace in \autoref{eq:Nf=2_trace_ss}. It is interesting to note that the limit $qT\to t$, $q\to 0$ only sees one of the two cones from the matrix integral, that associated with the flavor fugacity $w_1$. The fact that the coefficients of the trace suggests that there is an instanton complex constructed from the Poisson vertex algebra of the theory, similar to the construction in \cite{Khan:2026omj}, whose Hilbert-Poincare series is the above trace.  
\subsubsection{SU(2)~$N_f=3$ Theory}

\begin{figure}
    \centering
    \begin{tikzcd}
	& {\boxed{\gamma_1}} & \\
	{\boxed{\gamma_2}} & {\boxed{\gamma_5}} & {\boxed{\gamma_4}} \\
	& {\boxed{\gamma_3}}
	\arrow[from=1-2, to=2-2]
	\arrow[from=2-1, to=2-2]
	\arrow[from=2-3, to=2-2]
	\arrow[from=3-2, to=2-2]
\end{tikzcd}
    \caption{BPS quiver in the source/sink chamber of the SU(2) $N_f=3$ theory. The orientation of the arrows assigns $\gamma_5$ as the sole sink node.}
    \label{fig:Nf=3}
\end{figure}
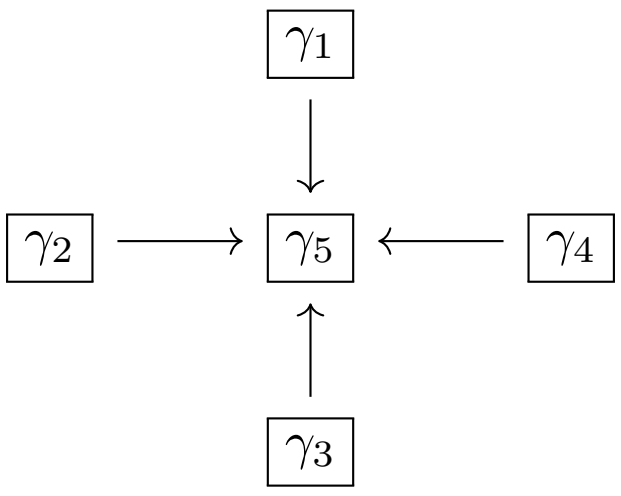
There are several other finite chambers we can find, with varying numbers of BPS states. For example, we have the following 3 chambers:
\begin{eqsp}
    &6 \text{ states} \quad \gamma_1, \gamma_2, \gamma_4, \gamma_5, \gamma_3+\gamma_5, \gamma_3 \\
    &7 \text{ states} \quad \gamma_2, \gamma_3, \gamma_5, \gamma_4+\gamma_5, \gamma_4, \gamma_1+\gamma_5, \gamma_1 \\
    &8 \text{ states} \quad \gamma_1,\ \gamma_2,\ \gamma_5,\ \gamma_3+\gamma_5,\ \gamma_4+\gamma_5,\ \gamma_3+\gamma_4+\gamma_5,\ \gamma_4,\ \gamma_3 \\
\end{eqsp}
The flavor charges are given by \cite{Cordova:2015nma}
\begin{eqsp}
    \gamma_{f_1}&=\frac{1}{4}\left(-\gamma_2-\gamma_3-\gamma_4+3\gamma_1\right)~,
    \\
    \gamma_{f_2}&=\frac{1}{2}\left(\gamma_2-\gamma_3-\gamma_4+\gamma_1\right)~,
    \\
    \gamma_{f_3}&=\frac{1}{4}\left(\gamma_2+\gamma_3-3\gamma_4+\gamma_1\right)~.
\end{eqsp}
We use the convention that $y_i=\text{Tr}(X_{\gamma_i})$ for $i=1,\cdots,4$ and $\prod_{i=1}^{4}y_i=1$. 
In each of these chambers, we can verify that the Schur index, computed using the trace of the KS monodromy operator (with flavor fugacities set to $1$), evaluates to,
\begin{eqsp}
    1+15q+100q^2+505q^3+2061q^4+7402q^5+\cdots 
\end{eqsp}
The order $q^{1}$ term has a coefficient of $15$, which matches with the dimension of the flavor symmetry algebra $\mf{so}(6)$. \\
Now, we re-evaluate the refined trace using the dressing and twist prescription in the source-sink chamber (note that the twist gives us $\mu(\gamma)=n_1+n_2+n_3+n_4$ for $\gamma=\sum_{i=1}^{5}n_i\gamma_i$). This gives us,
\begin{eqsp}
    \mathcal{O}_{5}(q,T)=\bigg(\prod_{i=1}^{4}E_{q,T}(X_{-\gamma_i})\bigg)\widetilde{E}_{q,T}(X_{-\gamma_5})\bigg(\prod_{i=1}^{4}E_{q,T}(X_{\gamma_i})\bigg)E_{q}(X_{\gamma_5})
\end{eqsp}
Now we evaluate the trace and include the prefactor $(q)_{\infty}(qT)_{\infty}$. The resulting expression has the following low-order expansion, 
\begin{eqsp}
    &1+15qT+(16T+84T^2)q^2+(16T+189T^2+300T^3)q^3+(16T+324T^2+896T^3+825T^4)q^4+\\&(16T+444T^2+2156T^3+2875T^4+1911T^5)q^5+\cdots 
\end{eqsp}
We can also repeat the procedure in the 6,7,8-state chambers and obtain other expressions for the trace of the refined KS operator. We have checked that low-order terms in these expansions match, allowing us to conjecture new identities between different expressions for the trace of the refined KS operator. \\

Perhaps more interestingly, we find that the UV matrix integral form of the ``Macdonald index'' also matches the IR computation from the monodromy trace prescription. The matrix integral is,
\begin{eqsp}
    \frac{1}{2}(q;q)_{\infty}(qT;q)_{\infty}\oint \frac{dz}{2\pi iz} \frac{(1-z^{\pm 2})(qz^{\pm 2};q)_{\infty}(qTz^{\pm 2};q)_{\infty}}{\prod_{i<j}^{4}((qT)^{1/2}z^{\pm 1}y_iy_j;q)_{\infty}}
\end{eqsp}
where we have chosen $y_1y_2y_3y_4=1$. Unlike the case with two fundamentals, the KS prescription (in any chamber allowed by our rules) agrees with the UV computation using the matrix integral (checked at low orders only). The difference may lie in the fact that the flavor charges now lie in the span of the $E$ nodes (so that every flavor moment map comes with a factor of $T$). This feature is shared by all the $(A_1,\mathfrak{g})$ theories, but not by the $\text{SU}(2)$ theory with two fundamentals. Of course, this is not the complete story, since the non-conformal pure $\text{SU}(2)$ theory also sees a mismatch, despite not having a continuous flavor symmetry. 
\section{Non-Examples}\label{sec:non_ex}
In this section, we give some example where the assumption in Theorem \ref{conj:wall_cross_inv} fails and if we naively apply the prescription to write the refined KS operator, it is not invariant. As we will explain in \autoref{sec:disc}, the examples discussed below illustrate the main obstacle in generalizing the prescription to arbitrary chambers of the Coulomb branch.
\subsection{Naive refined KS operator for $(A_2,A_{2,3,4})$ theories}
\begin{figure}[]
    \centering
\begin{tikzcd}
	&& {\boxed{\gamma_{1,1}}} && {\boxed{\gamma_{1,2}}} && \\
	&& {\boxed{\gamma_{2,1}}} && {\boxed{\gamma_{2,2}}} \\
	&&& {(A_2,A_2)} \\
	& {\boxed{\gamma_{1,1}}} && {\boxed{\gamma_{1,2}}} && {\boxed{\gamma_{1,3}}} \\
	& {\boxed{\gamma_{2,1}}} && {\boxed{\gamma_{2,2}}} && {\boxed{\gamma_{2,3}}} \\
	&&& {(A_2,A_3)} \\
	{\boxed{\gamma_{1,1}}} && {\boxed{\gamma_{1,2}}} && {\boxed{\gamma_{1,3}}} && {\boxed{\gamma_{1,4}}} \\
	{\boxed{\gamma_{2,1}}} && {\boxed{\gamma_{2,2}}} && {\boxed{\gamma_{{2,3}}}} && {\boxed{\gamma_{2,4}}} \\
	&&& {(A_2,A_4)}
	\arrow[from=1-3, to=1-5]
	\arrow[from=1-5, to=2-5]
	\arrow[from=2-3, to=1-3]
	\arrow[from=2-5, to=2-3]
	\arrow[from=4-2, to=4-4]
	\arrow[tail reversed, no head, from=4-2, to=5-2]
	\arrow[from=4-4, to=5-4]
	\arrow[from=4-6, to=4-4]
	\arrow[tail reversed, no head, from=4-6, to=5-6]
	\arrow[tail reversed, no head, from=5-2, to=5-4]
	\arrow[from=5-4, to=5-6]
	\arrow[from=7-1, to=7-3]
	\arrow[from=7-3, to=8-3]
	\arrow[from=7-5, to=7-3]
	\arrow[from=7-5, to=7-7]
	\arrow[from=7-7, to=8-7]
	\arrow[from=8-1, to=7-1]
	\arrow[from=8-3, to=8-1]
	\arrow[from=8-3, to=8-5]
	\arrow[from=8-5, to=7-5]
	\arrow[from=8-7, to=8-5]
\end{tikzcd}
    \caption{The BPS quivers of $(A_2,A_{2,3,4})$ Argyres-Douglas theories. To get the BPS spectrum of these theories in the chamber corresponding to these quiver, we mutate the BPS quiver of $(A_1,D_4),(A_1,E_{6,8})$ theories in the source/sink chamber to these quivers}
    \label{fig:E68_quiver}
\end{figure}
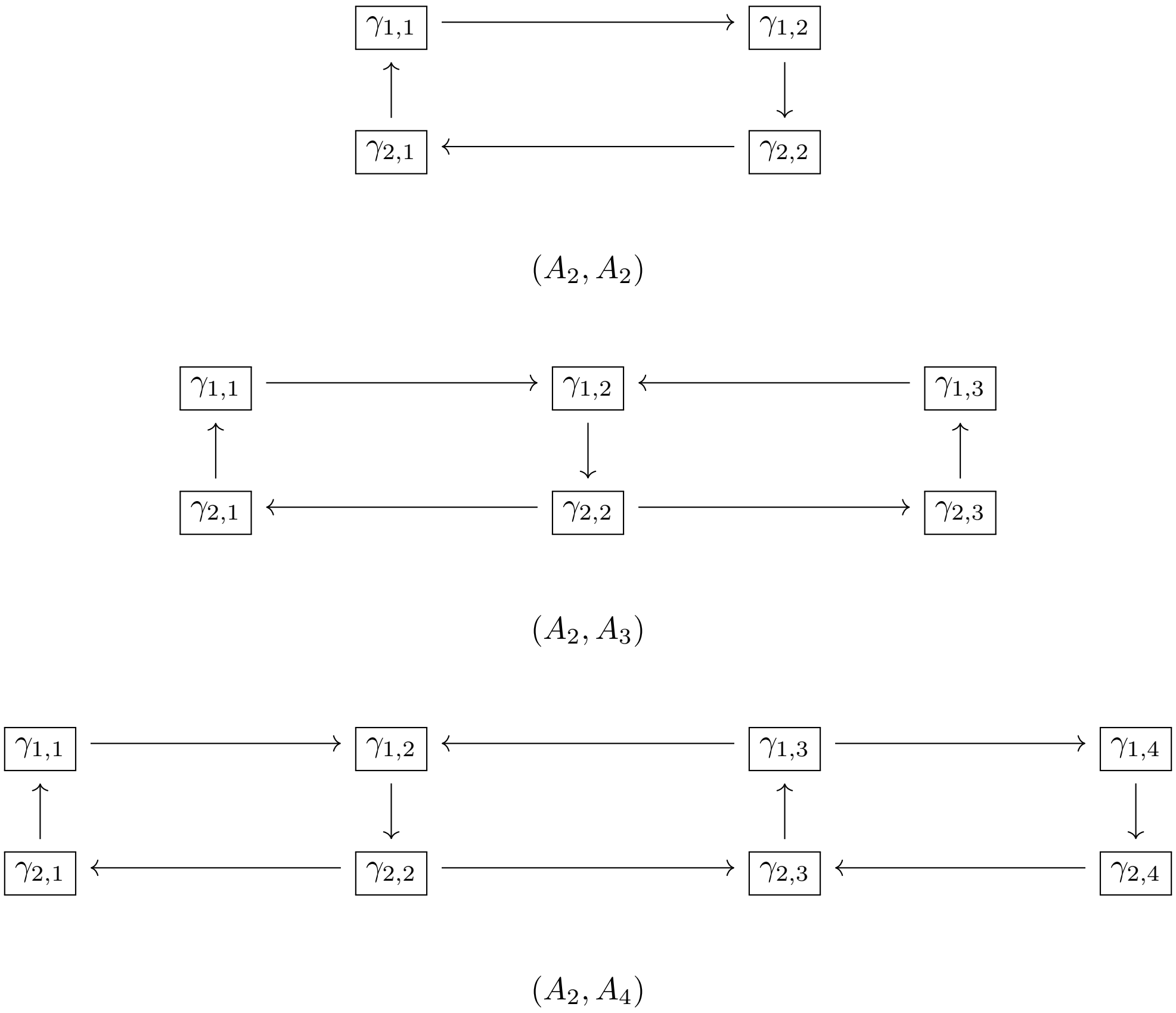

The BPS quivers in the \textit{canonical chamber} of $(A_2,A_{3,4,5})$ theory, also called the \textit{square quiver} is shown in \autoref{fig:E68_quiver}. 
It is well-known that the BPS quivers of the $(A_2,A_{2,3,4})$ theories shown in \autoref{fig:E68_quiver} are mutation equivalent to the BPS quivers of $(A_1,D_4),(A_1,E_{6,8})$ theories in the source/sink chamber:
\begin{eqsp}
    (A_1,D_4)\sim (A_2,A_2)~,\quad (A_1,E_6)\sim (A_2,A_3)~,\quad (A_1,E_8)\sim (A_2,A_4)~.
\end{eqsp}
Indeed, we have the following mutation relations:
\paragraph{$(A_2,A_2)$ theory.} The square $(A_2,A_2)$ quiver can be obtained from $(A_1,D_4)$ quiver by mutating at nodes $4,2,3$ in that order. The dictionary between the elementary BPS hypermultiplets for the two quivers is
    \footnote{Note that the dictionary is ambiguous up to a cyclic permutation of the nodes of the $(A_2,A_{2,3,4})$ quiver.}
\begin{eqsp}
\gamma_{2,1}=\gamma_1+\gamma_2,\quad  \gamma_{1,1}=-\gamma_4,\quad  \gamma_{2,2}=\gamma_3,\quad \gamma_{1,2}=-\gamma_2-\gamma_3~.
\end{eqsp}
The BPS spectrum in a  chamber obtained from the square quiver has six states given by  (in the increasing phase order)
\begin{eqsp}
    \gamma_{2,1},\gamma_{1,1},\gamma_{1,2},\gamma_{2,1}+\gamma_{2,2}+\gamma_{1,1},\gamma_{2,1}+\gamma_{2,2},\gamma_{2,2}~.
\end{eqsp}
Note that since the charges are not all positive charges, BPS rays must have entered and exited the half-plane $[\vartheta_{\mr{ss}},\vartheta_{\mr{ss}}+\pi)$ while moving from the source/sink chamber of $(A_1,D_4)$ to the canonical chamber of $(A_2,A_2)$.
If we naively apply the prescription, we get the following trace (with flavor fugacities set to 1)
\begin{eqsp}
(q)_\infty(qT)_\infty\mr{Tr}\,\CO(q,T)=1+\big(2T^{-1}+5+T\big)q+\big(2T^{-2}+9T^{-1}+19+3T+T^2\big)q^2+O(q^3)~,
\end{eqsp}
which is quite far from the intended trace 
\begin{eqsp}
    \CI_{\mr{M}}^{D_4}(q,T)=1+8Tq+(9T+27T^2)q^2+O(q^3)~.
\end{eqsp}
\paragraph{$(A_2,A_3)$ theory.} The square $(A_2,A_3)$ quiver can be obtained from $(A_1,E_6)$ quiver by mutating at nodes $6,3,4,2,6$ in that order. The dictionary between the elementary BPS hypermultiplets for the two quivers is
\begin{eqsp}
\gamma_{1,1}&=\gamma_{[1,2]},\quad  \gamma_{1,2}=-(\gamma_3+\gamma_6),\quad\gamma_{1,3}=\gamma_{[4,5]},
\\
\gamma_{2,1}&=\gamma_{[3,4]},\quad\gamma_{2,2}=-\gamma_{[2,4]}, \qquad\quad  \gamma_{2,3}=\gamma_{[2,3]}~.
\end{eqsp}
The BPS spectrum in a  chamber obtained from the square quiver has six states given by (in the increasing phase order) 
\begin{eqsp}
    \gamma_{1,1}, \gamma_{2,2}, \gamma_{1,2}+\gamma_{2,2},\gamma_{2,3},\gamma_{1,2}+\gamma_{1,3}+\gamma_{2,2},\gamma_{1,3},\gamma_{1,1}+\gamma_{2,1},\gamma_{2,1},\gamma_{1,2}~.
\end{eqsp}
Again the assumption in Theorem \ref{conj:wall_cross_inv} fails.
If we naively apply the prescription, we get the following trace (with flavor fugacities set to 1)
\begin{eqsp}
(q)^3_\infty(qT)^3_\infty\mr{Tr}\,\CO(q,T)&=1+\big(T^{-2}+T^{-1}-3+T\big)q+\big(T^{-4}-T^{-2}-2T+3T^2\big)q^2
\\
&+\big(T^{-6}-2T^{-4}+4T^{-3}-2T^{-2}-7T^{-1}+14-3T-5T^2+2T^3\big)q^3+O(q^4)~,
\end{eqsp}
which is again quite far from the intended trace 
\begin{eqsp}
    \CI_{\mr{M}}^{E_6}(q,T)=1+Tq^2+(T+T^2)q^3+O(q^4)~.
\end{eqsp}
\paragraph{$(A_2,A_4)$ theory.} Getting the square $(A_2,A_4)$ quiver from the $(A_1,E_8)$ quiver is quite nontrivial. But one can check that the $E_8$ Dynkin diagram can be obtained from $(A_2,A_4)$ square quiver by mutating at the nodes 
\begin{eqsp}
   (2,4),\ (2,3),\ (2,2),\ (2,4),\ (2,1),\ (1,2),\ (1,1)~.
\end{eqsp}
But the orientation of the arrows is not quite right.
To get to the appropriate orientation of the source/sink quiver of $(A_1,E_8)$ theory, we mutate the $E_8$ Dynkin diagram obtained above at the nodes $7,6,5,4,7,6,5,7,8,3$. 
This gives us the dictionary between the elementary BPS hypermultiplets for the two quivers is
\begin{eqsp}
\begin{aligned}\gamma_{1,1}&=\gamma_7,&\gamma_{1,2}&=\gamma_{[2,7]},&\gamma_{1,3}&=\gamma_1,
\\
\gamma_{1,4}&=\gamma_2+\gamma_3+\gamma_8-\gamma_4-\gamma_5,
&\gamma_{2,1}&=-(\gamma_{[3,7]}+\gamma_8),&\gamma_{2,2}&=\gamma_3+\gamma_4+\gamma_8,
\\
\gamma_{2,3}&=-(\gamma_2+2\gamma_3+\gamma_4+\gamma_8),&\gamma_{2,4}&=\gamma_4+\gamma_5 .\end{aligned}
\end{eqsp}
The BPS spectrum in a  chamber obtained from the square quiver has six states is given by (in the increasing phase order) 
\begin{eqsp}
    \gamma_{1,3},\gamma_{1,4},\gamma_{1,1},\gamma_{2,2},\gamma_{2,4},\gamma_{1,2}+\gamma_{2,2},\gamma_{1,1}+\gamma_{2,1},\gamma_{1,3}+\gamma_{1,4}+\gamma_{2,3},\gamma_{2,1},
\gamma_{1,3}+\gamma_{2,3},\gamma_{1,2},\gamma_{2,3}~.
\end{eqsp}
If we naively apply the prescription, we get the following trace (with flavor fugacities set to 1)
\begin{eqsp}
(q)^4_\infty(qT)^4_\infty\mr{Tr}\,\CO(q,T)&=1+\big(2T^{-3}-2-2T+T^2+T^3\big)q
\\
&+\big(3T^{-6}-6T^{-3}-T^{-2}+T^{-1}+1+2T+4T^2-6T^3+2T^4+T^6\big)q^2+O(q^3)
\end{eqsp}
which is again quite far from the intended trace 
\begin{eqsp}
    \CI_{\mr{M}}^{E_8}(q,T)=1+Tq^2+O(q^3)~.
\end{eqsp}
\subsection{Discussion}\label{sec:disc}
From the discussion above, we see that naively applying the proposal to a BPS quiver in an arbitrary chamber gives nonsensical results. As already noted, the reason is that in the process of moving from the source/sink chamber to the chamber of the square quiver, BPS rays exit and enter the half-plane corresponding to the source/sink chamber and Theorem \ref{conj:wall_cross_inv} does not apply. This illustrates the limitation of the proposal: the refinement is tied to the half-plane of the source/sink chamber and refinement is invariant on a path in the moduli space if and only if this half-plane is not crossed by  BPS particles (and antiparticles) as we move along the path. 
\paragraph{Acknowledgments.} The authors would like to thank Runkai Tao for collaboration at the initial stages of the work. R.K.S. would like to thank ICTS Bangalore for hospitality during the conference ``Worldsheet string theory and string field theory'' where part of this work was done. The work of R.K.S. is  supported by the Mani L. Bhaumik Institute for Theoretical Physics. The work of A.B. is supported by the
US Department of Energy under grant DE-SC1019775.
\paragraph{Statement of AI use.} The authors benefited from discussions with Anthropic's Claude model Fable 5.1 regarding quiver mutations and got relevant inputs in the proof of Lemma \ref{lemma:chamber_change}. Claude also provided the proofs of the identities in the appendix and helped in checking various formulas. The authors take responsibility for the results of this paper.    
\appendix
\providecommand{\qbin}[2]{\genfrac{[}{]}{0pt}{}{#1}{#2}_{q}}
\section{Proof of an identity obtained from pure $\mathcal{N}=2$ SYM}\label{app:SU(2)_id}
We simplify the expression for the trace of the refined KS operator for pure $\text{SU}(2)$ SYM. We show that the refined trace at $T=1$ agrees with the Schur index of the theory obtained using the matrix integral. We start with a more general identity.
\begin{proposition}\label{prop:pureSU2trace}
As formal power series in $q$, with coefficients polynomial in $T$,
\begin{equation}\label{eq:pureSU2refined}
(q;q)_\infty (qT;q)_\infty \sum_{a,b\ge 0}
\frac{T^{a}\, q^{a+b+2ab}}{(q;q)_a^2\,(q;q)_b\,(qT;q)_b}
= \sum_{m\ge 0} T^{m}\, q^{m(m+1)} .
\end{equation}
In particular, at $T=1$,
\begin{equation}\label{eq:pureSU2schur}
(q;q)_\infty^{2}\sum_{a,b\ge 0}\frac{q^{a+b+2ab}}{(q;q)_a^2\,(q;q)_b^2}
= \sum_{n\ge 0} q^{n(n+1)} .
\end{equation}
\end{proposition}

All series below are formal power series in $q$. Each rearrangement involves
only finitely many terms at each fixed power of $q$.

\begin{lemma}\label{lem:bsum}
For formal variables $z$ and $c$,
\begin{equation}
\sum_{b\ge 0}\frac{z^{b}}{(q;q)_b\,(c;q)_b}
= \frac{1}{(c;q)_\infty (z;q)_\infty}
\sum_{n\ge 0}\frac{(-1)^n c^n q^{\binom{n}{2}}\,(z;q)_n}{(q;q)_n} .
\end{equation}
\end{lemma}

\begin{proof}
By Euler's identity \cite{andrews1998theory,gasper2004basic},
$(z;q)_n/(z;q)_\infty = 1/(zq^n;q)_\infty = \sum_{b\ge0} z^b q^{nb}/(q;q)_b$.
Hence the right-hand side equals
\begin{equation}
\frac{1}{(c;q)_\infty}\sum_{b\ge0}\frac{z^b}{(q;q)_b}
\sum_{n\ge0}\frac{(-1)^n q^{\binom n2}(cq^b)^n}{(q;q)_n}
= \frac{1}{(c;q)_\infty}\sum_{b\ge0}\frac{z^b}{(q;q)_b}\,(cq^b;q)_\infty
= \sum_{b\ge0}\frac{z^b}{(q;q)_b\,(c;q)_b},
\end{equation}
where we used Euler's second identity
$\sum_{n\ge0}(-1)^n q^{\binom n2}x^n/(q;q)_n=(x;q)_\infty$.
\end{proof}

\begin{lemma}\label{lem:finite}
For every integer $m\ge 0$,
\begin{equation}
C_m := \sum_{a=0}^{m}(-1)^{m-a}\, q^{\,a+\binom{m-a+1}{2}}\,
\qbin{m}{a}\qbin{m+a}{a} = q^{m(m+1)} .
\end{equation}
\end{lemma}

\begin{proof}
Let us denote the coefficients of $x^m$ of a formal series $f(x)=\sum_{m\in\IZ}f_mx^m$ by $[x^m]f:=f_m$. Then using $q$-binomial theorem, we get ${\qbin{m+a}{a}} = [x^{a}]\,(x;q)_{m+1}^{-1}$. Then
\begin{equation}
C_m = [x^{0}]\left(\frac{1}{(x;q)_{m+1}}
\sum_{a=0}^{m}\qbin{m}{a}(-1)^{m-a}q^{\,a+\binom{m-a+1}{2}}x^{-a}\right).
\end{equation}
Setting $k=m-a$ and using $\binom{k+1}{2}-k=\binom{k}{2}$, the inner sum becomes
\begin{equation}
\Big(\frac{q}{x}\Big)^{m}\sum_{k=0}^{m}\qbin{m}{k}(-1)^k q^{\binom{k+1}{2}}
\Big(\frac{x}{q}\Big)^{k}
= \Big(\frac{q}{x}\Big)^{m}\sum_{k=0}^{m}\qbin{m}{k}(-1)^k q^{\binom{k}{2}}x^{k}
= \Big(\frac{q}{x}\Big)^{m}(x;q)_m ,
\end{equation}
by the finite $q$-binomial theorem. Since $(x;q)_m/(x;q)_{m+1}=(1-q^m x)^{-1}$,
\begin{equation}
C_m = q^{m}\,[x^{m}]\,\frac{1}{1-q^{m}x} = q^{m}\cdot q^{m^2} = q^{m(m+1)} .
\end{equation}
\end{proof}

\begin{proof}[Proof of Proposition~\ref{prop:pureSU2trace}]
Apply Lemma~\ref{lem:bsum} with $c=qT$ and $z=q^{1+2a}$. Since
$(z;q)_n/(z;q)_\infty = 1/(q^{1+2a+n};q)_\infty = (q;q)_{2a+n}/(q;q)_\infty$,
\begin{equation}
\sum_{b\ge0}\frac{q^{b(1+2a)}}{(q;q)_b\,(qT;q)_b}
= \frac{1}{(q;q)_\infty(qT;q)_\infty}
\sum_{n\ge0}(-1)^n T^n q^{\binom{n+1}{2}}\,\frac{(q;q)_{2a+n}}{(q;q)_n} .
\end{equation}
The prefactor $(q;q)_\infty(qT;q)_\infty$ in \eqref{eq:pureSU2refined} cancels,
and the left-hand side becomes
\begin{equation}
\sum_{a,n\ge0}(-1)^n\,T^{a+n}\,q^{\,a+\binom{n+1}{2}}\,
\frac{(q;q)_{2a+n}}{(q;q)_a^2\,(q;q)_n} .
\end{equation}
Collecting terms with $a+n=m$ and using
$\dfrac{(q;q)_{m+a}}{(q;q)_a^2(q;q)_{m-a}}=\qbin{m}{a}\qbin{m+a}{a}$,
the coefficient of $T^m$ is exactly $C_m$ of Lemma~\ref{lem:finite}, which
equals $q^{m(m+1)}$. Setting $T=1$, so that $(qT;q)_b\to(q;q)_b$ and
$(qT;q)_\infty\to(q;q)_\infty$, gives \eqref{eq:pureSU2schur}.
\end{proof}

Let us now simplify the matrix integral formula for the Schur index, for a more general work on this subject, see \cite{Lu:2025ecb}.
Writing $x=z^2$ and using the Jacobi triple product 
\begin{eqsp}
   \theta(q;x)=\sum_{n\in\mathbb Z}(-1)^n q^{\binom n2}x^n=(x;q)_\infty(q/x;q)_\infty(q;q)_\infty~, 
\end{eqsp}
we get 
\begin{eqsp}
\frac{(q;q)_\infty^2}{2}\oint\frac{dz}{2\pi i z}\,(1-z^{\pm2})\,(qz^{\pm2};q)_\infty^2
&= \frac12\,\mathrm{CT}_x\big[\theta(q;x)\,\theta(q;x^{-1})\big]
\\
&= \frac12\sum_{n\in\mathbb Z}q^{n(n-1)}
\\
&= \sum_{n\ge0}q^{n(n+1)} .
\end{eqsp}
where $\mathrm{CT}_x[\cdot]$ is shorthand for retaining the constant term in $x$ of the power series expansion (implemented by the residue integral).
Hence the infrared (KS trace) and ultraviolet (matrix integral) expressions for
the Schur index of pure $\mr{SU(2)}$ agree. This proves a formula in \cite{Cordova:2015nma}. 
\bibliography{mtc}
\end{document}